\documentclass[11pt,a4paper,nofootinbib,superscriptaddress,aps]{revtex4-2}
\usepackage{graphicx,float,wrapfig,subfig}
\usepackage{amsfonts,amsmath,amssymb,amstext}
\usepackage{latexsym}
\usepackage{bm}
\usepackage{color}
\usepackage{xcolor}
\usepackage[normalem]{ulem}
\usepackage{MnSymbol}
\usepackage[colorlinks=true,linktocpage=true,linkcolor=blue,citecolor=blue]{hyperref}
\usepackage{slashed}
\usepackage{verbatim}
\usepackage{braket}
\usepackage{orcidlink}
\usepackage{cancel}
\usepackage{booktabs}
\usepackage{placeins}

\newcommand{\rhoh}{\rho_{3/2}}          
\newcommand{\Sig}{\Sigma}
\newcommand{\dd}{\mathrm{d}}
\newcommand{\ii}{\mathrm{i}}
\newcommand{\Tr}{\mathrm{Tr}}
\newcommand{\nh}{\hat{\bm n}}
\newcommand{\Lh}{\hat{\bm L}}
\newcommand{\Bh}{\hat{\bm B}}
\newcommand{\bh}{\hat{\bm b}}

\newcommand{\Lam}{\Lambda(1520)}
\newcommand{\expv}[1]{\langle #1\rangle}

\begin{document}
\raggedbottom

\title{Spin polarization and tensor alignment of spin-$3/2$ baryons in relativistic heavy-ion collisions}
\author{Durgesh Bhatt}
\email{durgesh.bhatt@cern.ch}
\affiliation{Department of Physics, Indian Institute of Technology Bombay, Mumbai 400076, India.}
\author{Anowar Shaikh}
\email{20004634@iitb.ac.in}
\affiliation{Department of Physics, Indian Institute of Technology Bombay, Mumbai 400076, India.}
\author{Sadhana Dash}
\email{sadhana@phy.iitb.ac.in}
\affiliation{Department of Physics, Indian Institute of Technology Bombay, Mumbai 400076, India.}

\begin{abstract}
Spin polarization and tensor alignment of spin-$3/2$ baryons can provide complementary information on rotational motion, anisotropic expansion and spin correlations in relativistic heavy-ion collisions. Using the helicity formalism, we relate the irreducible polarization moments of the spin-$3/2$ density matrix to experimentally accessible decay angular distributions. For parity-conserving two-body decays into a spin-$1/2$ baryon and a pseudoscalar meson, the full angular distribution probes all five independent quadrupole components when the daughter spin is unobserved. While the quadrupole contribution is independent of the decay helicity asymmetry, sensitivity to vector and octupole moments requires a nonzero helicity asymmetry or additional daughter-spin information. We investigate how finite event-plane resolution mixes the Cartesian components of the quadrupole polarization tensor. Under the assumptions of equal transverse diagonal quadrupole components and symmetric, factorized event-plane errors, we obtain the scalar event-plane resolution correction for spin-$3/2$ baryons. Using $\Lambda(1520)\rightarrow pK^-$ as an illustrative decay channel, we numerically test the polar angular distribution and the corresponding event-plane resolution correction for axially symmetric spin states. Comparison with spin-1 vector mesons illustrates the common rank-two origin of the event-plane resolution correction. We develop a phenomenological model for $\Lambda(1520)$ spin alignment incorporating thermal vorticity, hydrodynamic shear and anisotropic chromodynamic field fluctuations. In the weak-coupling limit of the adopted spin-density-matrix ansatz, the rotational contribution to quadrupole polarization is quadratic in thermal vorticity, whereas the effective shear contribution is linear in the shear tensor.
\end{abstract}

\maketitle

\section{Introduction}\label{sec:intro}
Relativistic heavy-ion collisions at the Relativistic Heavy Ion Collider (RHIC) and the Large Hadron Collider (LHC) produce strongly interacting matter at extreme temperatures and energy densities~\cite{STAR:2005WhitePaper,PHENIX:2005WhitePaper,BuszaRajagopalSchee:2018}. The resulting quark-gluon plasma (QGP) exhibits collective flow described by relativistic viscous hydrodynamics~\cite{RomatschkeRomatschke:2007,HeinzSnellings:2013,GaleJeonSchenke:2013}. In noncentral collisions, the finite impact parameter gives the system initial orbital angular momentum normal to the reaction plane. Transfer of part of this angular momentum to the medium can generate vortical motion~\cite{BetzGyulassyTorrieri:2007,BecattiniPiccininiRizzo:2008,Becattini:2015EPJC,*Becattini:2018VorticityErratum,JiangLinLiao:2016,*JiangLinLiao:2017Erratum}. Spin-orbit interactions and spin-vorticity coupling can polarize the emitted hadrons~\cite{Voloshin:2004,LiangWang:2005PRL,*LiangWang:2006Erratum,Becattini:2013,BecattiniLisa:2020}. Their polarization thus probes the collective dynamics of the QGP alongside conventional momentum-space observables~\cite{Becattini:2022Review,BecattiniEtAl:2024Review,NiidaVoloshin:2024Review,DeyEtAl:2026Review}.

Early searches for global hyperon polarization were consistent with zero~\cite{STAR:2007GlobalPol,*STAR:2017GlobalPolErratum}. STAR subsequently established global $\Lambda$ and $\bar{\Lambda}$ polarization in {Au+Au} collisions~\cite{STAR:2017}. Measurements at RHIC and HADES show an overall decrease in global hyperon polarization with increasing collision energy~\cite{STAR:2018GlobalPol,STAR:2021GlobalPol3GeV,HADES:2022GlobalPol,STAR:2023GlobalPolBES}. STAR also measured global hyperon polarization in isobar collisions at $200$~GeV~\cite{STAR:2025IsobarGlobalPol} and extended the measurements in the second phase of the Beam Energy Scan~\cite{STAR:2026GlobalPolBESII,STAR:2026DifferentialPolBESII}. At the LHC, the ALICE results are consistent with zero within uncertainties~\cite{ALICE:2019LamPol,*ALICE:2022GlobalPolErratum}. Hydrodynamic and transport calculations with thermal vorticity broadly reproduce this trend~\cite{Becattini:2013,KarpenkoBecattini:2017,Becattini:2017,XieWangCsernai:2017,LiPangWangXia:2017}. Global measurements characterize the average spin orientation relative to the orbital angular momentum. Measurements of local hyperon polarization, including its beam-direction component~\cite{STAR:2019LongPol,ALICE:2022LongPol,ALICE:2026LongPol}, probe momentum-dependent components of the spin vector and have motivated studies of hydrodynamic shear and other gradients~\cite{BecattiniKarpenko:2018Local,BBP:2021,FuEtAl:2021Shear,BecattiniEtAl:2021Local}. These measurements primarily probe vector polarization.

Vector-meson spin alignment probes the quadrupole part of the spin distribution. For a spin-1 meson, the density matrix element $\rho_{00}$ gives the population of the $m=0$ substate along the chosen quantization axis, with $\rho_{00}=1/3$ for an unpolarized ensemble. In its early measurements of $K^{*0}$ and $\phi$ mesons, STAR used the normal to the reconstructed event plane as a proxy for the system's orbital angular momentum axis and found $\rho_{00}$ consistent with the unpolarized reference value~\cite{STAR:2008SpinAlignment}. ALICE reported values below $1/3$ for both mesons at low transverse momentum in {Pb--Pb} collisions~\cite{ALICE:2020}. In {Au+Au} collisions at lower beam energies, STAR found an unexpectedly large positive deviation for $\phi$ mesons. The $K^{*0}$ measurements were consistent with $1/3$ within uncertainties~\cite{STAR:2023}. ALICE also measured $J/\psi$ polarization relative to the event plane and prompt $D^{*+}$ alignment in {Pb--Pb}~\cite{ALICE:2023JpsiEventPlane,ALICE:2025DstarPbPb}. Nonprompt $D^{*+}$ measurements in $pp$ provide a baseline for alignment from weak beauty-hadron decays~\cite{ALICE:2023Dstar,ALICE:2026DstarPP}. The dependence on species and collision kinematics poses a challenge for a common microscopic description~\cite{BecattiniEtAl:2024Review,NiidaVoloshin:2024Review,Niida:2026Review}.

Quark recombination relates vector-meson alignment to the spins of the constituent quark and antiquark~\cite{LiangWang:2005PLB}. In a simple recombination model with independent constituent spins polarized along a common quantization axis, the leading deviation from the unpolarized value is proportional to the product of the two polarizations. This quadratic dependence suppresses the deviation for small constituent polarizations induced by vorticity or magnetic fields~\cite{YFWW:2018}. Conventional estimates based on average constituent polarization fall short of the large $\phi$ alignment measured by STAR~\cite{STAR:2023}. This motivates studies of spatially varying vorticity~\cite{XiaEtAl:2021LocalAlignment} and anisotropic spin correlations generated by effective meson-field fluctuations or pre-equilibrium color fields~\cite{ShengOlivaWang:2020Phi,*ShengOlivaWang:2022PhiErratum,Sheng:2023,Kumar:2023glasma,Kumar:2023alignment}. Calculations also find contributions from second-order gradients of the meson distribution~\cite{KumarYangGubler:2024} and from second-order local-equilibrium terms, including thermal vorticity~\cite{YangEtAl:2025ZubarevAlignment}. The local-equilibrium analysis identifies a first-order shear response as dissipative~\cite{YangEtAl:2025ZubarevAlignment}, and a linear-response calculation obtains alignment linear in thermal shear~\cite{Dong:2024}. Genuine spin correlations arise from microscopic interactions, and induced spin correlations can arise from averaging over other degrees of freedom~\cite{Lv:2024}. These correlations and local spin-density fluctuations~\cite{XuHuang:2024SpinFluctuations} can affect alignment even when the mean constituent polarizations are small.

Spin-$3/2$ baryons provide access to octupole polarization in addition to the vector and quadrupole moments. Their $4\times4$ Hermitian density matrix has unit trace and fifteen independent real parameters, comprising three vector, five quadrupole and seven octupole components~\cite{Kim:1992,SongChang:2019,Zhao:2022}. The quadrupole and octupole provide information about the spin distribution beyond its mean. Covariant and helicity formalisms relate these moments to decay distributions and polarization transfer~\cite{Kim:1992,PerottiEtAl:2019,Zhang:2024omega}. Higher-rank polarization also probes spin-dependent fragmentation in $e^+e^-$ annihilation~\cite{Zhao:2022}. Within quark-combination models, the quadrupole and octupole moments of spin-$3/2$ baryons are sensitive to local two- and three-quark spin correlations, respectively~\cite{YFWW:2018,Zhang:2024,Lv:2026}. In the conventional quark model, $\Lam$ has internal orbital angular momentum $L=1$ coupled to constituent spin $S=1/2$~\cite{KlemptEtAl:2020HyperonSpectroscopy}. Relating its polarization moments to quark spin correlations requires accounting for this orbital contribution to the parent spin.

Weak decays with a nonzero helicity asymmetry and polarization measurements of daughter baryons can probe vector and octupole moments~\cite{Kim:1992,PerottiEtAl:2019,Zhang:2024omega}. BESIII studied $\Omega^-$ multipole polarization using sequential weak decays~\cite{BESIII:2021OmegaSpin}. In {Au+Au} collisions, STAR inferred global $\Omega$ vector polarization from daughter $\Lambda$ polarization using an assumed spin-transfer coefficient. The result was consistent with zero within uncertainties~\cite{STAR:2021MultiStrangePol,*STAR:2023MultiStrangePolErratum}. The second phase of the RHIC Beam Energy Scan extended these measurements to lower energies~\cite{STAR:2026GlobalPolBESII}. Levine's CLAS analysis and the GlueX measurement extracted $\Lam$ spin density matrix elements from the $pK^-$ decay in photoproduction~\cite{Levine:2016Lambda1520,GlueX:2022}. ALICE reconstructed this same channel in $pp$, $p$--Pb and {Pb--Pb} to study resonance production and yield suppression~\cite{ALICE:2020Lambda1520SmallSystems,ALICE:2019Lambda1520PbPb,ALICE:2026Lambda1520Suppression}. These yield measurements establish that $\Lam$ can be reconstructed in heavy-ion collisions. The proton angular distribution in the parity-conserving $pK^-$ channel provides a separate probe of tensor alignment relative to the collision geometry.

To complement studies of constituent-quark spin correlations~\cite{Zhang:2024,Lv:2026}, we develop a framework for extracting the tensor alignment of spin-$3/2$ baryons in relativistic heavy-ion collisions using $\Lam\to pK^-$. Helicity projectors connect the decay angular distribution to the irreducible Cartesian spin moments. For parity-conserving decays with unobserved daughter spin, the full angular distribution probes all five quadrupole components. Integrating over the azimuth selects the quadrupole projection measured by $\rhoh$, the combined $|m|=3/2$ population with an unpolarized reference value of $1/2$. We study how finite event-plane resolution mixes the quadrupole components. In the adopted rest-frame model, the event-plane error acts as a rigid rotation about the beam axis, preserving the beam-axis alignment. For symmetric, factorized plane errors, the conventional scalar correction for vector mesons~\cite{TTZ:2018,*TTZ:2023erratum,ALICE:2020} applies when the two diagonal quadrupole components transverse to the true quantization axis are equal. Toy Monte Carlo simulations test the polar distribution and scalar correction for axially symmetric spin states. We use the beam-axis projection to formulate a phenomenological model for the leading tensor response to thermal vorticity, hydrodynamic shear and anisotropic chromodynamic field fluctuations.

Sections~\ref{sec:rho} and~\ref{sec:decay} introduce the spin density matrix and decay angular distributions. Section~\ref{sec:ep} treats finite event-plane resolution. Section~\ref{sec:monte_carlo} presents the Monte Carlo tests and comparison with spin-1 alignment. Section~\ref{sec:lam} develops the phenomenological model, and Sec.~\ref{sec:sum} summarizes the results. Appendices~\ref{app:spin32_matrices} and~\ref{app:decay} provide spin-operator identities and decay-formalism derivations, respectively. Appendix~\ref{app:mc} describes event generation and fit quality. We use natural units $\hbar=c=1$.

\section{Spin-3/2 density matrix}\label{sec:rho}

\subsection{Spin space and physical constraints}
The spin density matrix describes the polarization of a particle ensemble and accommodates both pure and mixed states. The density-matrix and statistical-tensor formalism provides a general framework for describing spin polarization~\cite{Fano:1957}. Early applications to spin-$3/2$ particles include resonance production by leptons and covariant descriptions of polarization~\cite{Song:1967,KimSong:1977,ChoiLeeSong:1989}. We adopt the spin-$3/2$ framework of Refs.~\cite{SongChang:2019,Zhao:2022} to describe baryons produced in relativistic heavy-ion collisions. The momentum and event selections defining the ensemble are held fixed and suppressed in the notation.

For a massive particle of spin $J$, the rest-frame spin space has dimension $2J+1$. The spin state of a spin-$3/2$ baryon is therefore described by a $4\times4$ matrix $\rho$. We choose the ordered basis $\{|3/2,m\rangle\}$ with $m=3/2,1/2,-1/2,-3/2$ and define $\rho_{mm'}=\langle 3/2,m|\rho|3/2,m'\rangle$. A physical density matrix satisfies
\begin{equation}
\rho^\dagger=\rho,\qquad \Tr\rho=1,\qquad \rho\succeq0.
\label{eq:rho_physical}
\end{equation}
The diagonal elements are the probabilities of the corresponding spin projections, while the off-diagonal elements describe coherences between basis states. Hermiticity leaves four real diagonal elements and six independent complex off-diagonal elements. The unit-trace condition leaves fifteen independent real parameters subject to positivity. The formalism allows coherences and unequal populations of opposite projections.

The purity $\Tr(\rho^2)$ is independent of the spin quantization axis. For a spin-$3/2$ state it satisfies
\[
\tfrac14\leq\Tr(\rho^2)\leq1.
\]
The lower limit is attained only by the maximally mixed state $\rho=I_4/4$, and the upper limit only by pure states, for which $\rho^2=\rho$. The bound is a necessary constraint on a physical spin state, which must also satisfy the full positive-semidefinite condition in Eq.~\eqref{eq:rho_physical}. Appendix~\ref{app:spin32_matrices} derives the bounds and expresses the purity in terms of the polarization moments.

In units with $\hbar=1$, the spin operators $J_i$ ($i=x,y,z$) obey
\begin{equation}
[J_i,J_j]=\ii\epsilon_{ijk}J_k,\qquad \sum_iJ_i^2=\tfrac{15}{4}I_4.
\label{eq:spin_algebra}
\end{equation}
Appendix~\ref{app:spin32_matrices} gives their explicit matrices. The spin operators refer to an arbitrary orthonormal triad in the baryon rest frame. We specify how the axes are tied to experimental reference directions when defining the decay observables in Sec.~\ref{sec:decay}.

\subsection{Cartesian multipole decomposition}
The fifteen polarization parameters can be organized according to their transformation under rotations. For spin-$3/2$ particles, the operator space contains irreducible ranks $0,1,2,3$, with $1+3+5+7=16$ components. The scalar is fixed by normalization, leaving three vector, five quadrupole and seven octupole components. Each sector transforms within its own rank under a rotation. This organization is particularly useful for determining which components mix when the quantization axes are changed.

Following the Cartesian spin-tensor conventions of Refs.~\cite{Zhao:2022,Zhang:2024omega}, we construct the irreducible spin operators of ranks one, two, and three from the spin-$3/2$ generators $J_i$ as
\begin{align}
\Sig_i&=J_i,\nonumber\\
\Sig_{ij}&=\tfrac12\{J_i,J_j\}-\tfrac54\delta_{ij}I_4,\label{eq:quadrupole_operator}\\
\Sig_{ijk}&=\tfrac16\sum_{\rm perm}J_iJ_jJ_k
-\tfrac{41}{60}\bigl(\delta_{ij}J_k+\delta_{jk}J_i+\delta_{ki}J_j\bigr).
\label{eq:octupole_operator}
\end{align}
The permutation sum includes all six orderings, with repeated terms retained when indices coincide. These Hermitian operators have zero matrix trace. The rank-two and rank-three operators are symmetric and have vanishing spatial traces, $\sum_i\Sig_{ii}=0$ and $\sum_i\Sig_{iik}=0$. The subtraction terms remove the scalar and vector contributions from the quadratic and cubic products, respectively.

We define the vector, quadrupole, and octupole polarization moments as the expectation values of the corresponding irreducible spin operators,
\begin{equation}
P_i=\Tr(\rho\Sig_i),\qquad
T_{ij}=\Tr(\rho\Sig_{ij}),\qquad
R_{ijk}=\Tr(\rho\Sig_{ijk}).
\label{eq:polarization_moments}
\end{equation}

Here $P_i$ is the mean spin component, so $|\bm P|\le3/2$; it is not a polarization vector normalized to unit maximum magnitude. The symmetric traceless tensors $T_{ij}$ and $R_{ijk}$ describe quadrupole and octupole polarization. Repeated Cartesian indices are summed over all ordered values $x,y,z$, including the multiplicities of symmetry-related components.

Orthogonality of the operator sectors under the matrix-trace inner product gives the complete expansion
\begin{equation}
\rho=\tfrac14\Bigl[I_4+\tfrac45P_i\Sig_i+\tfrac23T_{ij}\Sig_{ij}+\tfrac89R_{ijk}\Sig_{ijk}\Bigr].
\label{eq:rho}
\end{equation}
The coefficients $4/5$, $2/3$ and $8/9$ are fixed by the operator normalization: tracing Eq.~\eqref{eq:rho} with each operator must reproduce Eq.~\eqref{eq:polarization_moments}. Appendix~\ref{app:spin32_matrices} provides these contractions explicitly. Hermiticity and unit trace follow for real polarization moments with the stated tensor symmetries, but positivity must still be imposed on the full matrix. Separate bounds on individual moments are not sufficient.

\subsection{Tensor alignment along a quantization axis}
Let $\nh$ be a unit vector that specifies the quantization axis in the baryon rest frame. The spin-projection operator along this axis is $J_n\equiv n_iJ_i$, where $n_i$ are the Cartesian components of $\nh$. Its eigenstates $|\nh;m\rangle$ satisfy $J_n|\nh;m\rangle=m|\nh;m\rangle$, with spin-projection quantum number $m=\pm3/2,\pm1/2$. The mean spin along the axis is $\Tr(\rho J_n)=n_iP_i$. The spin-alignment observable $\rhoh(\nh)$ is the combined population of the two $|m|=3/2$ substates along $\nh$,
\begin{equation}
\rhoh(\nh)=\langle\nh;3/2|\rho|\nh;3/2\rangle
+\langle\nh;-3/2|\rho|\nh;-3/2\rangle.
\label{eq:combined_population}
\end{equation}

The complementary spin population $\rho_{1/2}(\nh)$ sums the probabilities of the two $|m|=1/2$ substates, so $\rhoh(\nh)+\rho_{1/2}(\nh)=1$. In the spin-1 case, the commonly measured alignment observable $\rho_{00}$ gives the probability of the single $m=0$ substate~\cite{ALICE:2020,STAR:2023}.

Let $\Pi_{3/2}(\nh)$ and $\Pi_{\lvert m\rvert=1/2}(\nh)$ denote the orthogonal projectors onto the $|m|=3/2$ and $|m|=1/2$ subspaces, respectively. The squared spin-projection operator has the spectral decomposition $J_n^2=\tfrac94\Pi_{3/2}+\tfrac14\Pi_{\lvert m\rvert=1/2}$. Since $\Pi_{3/2}+\Pi_{\lvert m\rvert=1/2}=I_4$, this gives
\begin{equation}
\Pi_{3/2}(\nh)=\tfrac12\bigl(J_n^2-\tfrac14I_4\bigr).
\label{eq:alignment_projector}
\end{equation}
 Using the irreducible quadrupole spin operator $\Sig_{ij}$ and its expectation value $T_{ij}$ from Eqs.~\eqref{eq:quadrupole_operator} and~\eqref{eq:polarization_moments}, we obtain
\begin{equation}
\rhoh(\nh)=\Tr[\rho\Pi_{3/2}(\nh)]
=\tfrac12[1+n_in_jT_{ij}].
\label{eq:rho32}
\end{equation}
The alignment along $\nh$ is fixed by the quadrupole projection $n_in_jT_{ij}$. Along the $z$ axis the difference between the two combined populations is
\begin{equation}
T_{zz}=\rhoh(\hat{\bm z})-\rho_{1/2}(\hat{\bm z})
=2\rhoh(\hat{\bm z})-1.
\label{eq:longitudinal_alignment}
\end{equation}
Positive and negative values of $T_{zz}$ indicate a larger population of the $|m_z|=3/2$ and $|m_z|=1/2$ substates, respectively. The longitudinal moments $P_z$, $T_{zz}$, and $R_{zzz}$ correspond to $S_L$, $S_{LL}$, and $S_{LLL}$ in Refs.~\cite{Zhao:2022,Zhang:2024omega}.

The physical range is $0\le\rhoh(\nh)\le1$, and reversing the axis leaves the combined population unchanged. For the completely unpolarized state, $\rho=I_4/4$, all non-scalar moments vanish and $\rhoh=1/2$ along every axis. A value of $1/2$ on a given axis implies that its quadrupole projection vanishes. Other quadrupole components and the vector and octupole moments can still be nonzero.

For the same spin ensemble evaluated along an orthonormal rest-frame triad $(\nh_1,\nh_2,\nh_3)$, Eq.~\eqref{eq:rho32} and the tracelessness of $T_{ij}$ give
\begin{equation}
\rhoh(\nh_1)+\rhoh(\nh_2)+\rhoh(\nh_3)=\tfrac32.
\label{eq:sumrule}
\end{equation}
The sum rule holds for any production mechanism. Populations reconstructed from the same decay-direction second moments satisfy it algebraically.

The distinction between the full spin state and a single alignment component also determines the information accessible in a decay measurement. For a parity-conserving $3/2\to1/2+0$ decay with unobserved daughter spin, the full two-dimensional angular distribution probes the five quadrupole components. Integration over the daughter azimuth about one axis retains only its longitudinal component. We derive this connection in Sec.~\ref{sec:decay}.

\section{Decay angular distributions}\label{sec:decay}

\subsection{Kinematics and helicity amplitudes}
We consider the two-body decay $B(J=3/2)\to b(s=1/2)+P(0)$ of a spin-$3/2$ baryon into a spin-$1/2$ baryon and a pseudoscalar meson, with the daughter-baryon spin unobserved. In the parent rest frame, the unit vector along the daughter-baryon momentum $\bm p_b^*$ is
\begin{equation}
\nh\equiv\frac{\bm p_b^*}{|\bm p_b^*|}
=(\sin\theta^*\cos\phi^*,\sin\theta^*\sin\phi^*,\cos\theta^*).
\end{equation}
Here $\theta^*$ and $\phi^*$ are the polar and azimuthal decay angles relative to the specified orthonormal rest-frame axes. The daughter-baryon direction supplies the axis $\nh$ for the spin projections of Sec.~\ref{sec:rho} and fixes the sign convention for the parity-odd angular terms.

Our principal application is $\Lam\to pK^-$. Coupling the final-state spin $1/2$ to the parent spin $3/2$ allows relative orbital angular momentum $L=1$ or $2$. The intrinsic parities $\eta_{\Lam}=-1$, $\eta_p=+1$, and $\eta_{K^-}=-1$~\cite{PDG:2026} make the parity-conservation condition $\eta_{\Lam}=\eta_p\eta_{K^-}(-1)^L$ select even $L$. The channel is therefore a strong $D$-wave decay with $L=2$.

Let $M$ denote the parent spin projection on the rest-frame $z$ axis and $h=\pm1/2$ the daughter-baryon helicity, its spin projection along $\nh$. The spin-zero meson has zero helicity, so the two-body helicity difference is $h$. The angular decay amplitude is
\begin{equation}
\mathcal A_{Mh}(\theta^*,\phi^*)=
\sqrt{\frac{2J+1}{4\pi}}\,H_hD^{J*}_{Mh}(\phi^*,\theta^*,0),\qquad J=3/2.
\label{eq:helicity_amplitude}
\end{equation}
Here $H_h$ is the reduced helicity amplitude and $D^J_{Mh}$ is the Wigner rotation matrix element. We use $D^J_{Mh}(\phi,\theta,0)=e^{-\ii M\phi}d^J_{Mh}(\theta)$, where $d^J_{Mh}$ is the reduced Wigner matrix element. Equation~\eqref{eq:helicity_amplitude} uses the Jacob--Wick helicity formalism~\cite{JacobWick:1959,Chung:1971}.

For the normalized angular distribution, we absorb the overall decay strength by choosing $\sum_h|H_h|^2=1$ and define the helicity weights $w_h=|H_h|^2$. Summing over the unobserved daughter helicities gives
\begin{equation}
W(\theta^*,\phi^*)\equiv\frac1N\frac{\dd N}{\dd\Omega^*}
=\frac1\pi\sum_{M,M'}\rho_{MM'}\sum_{h=\pm1/2}w_h
D^{3/2*}_{Mh}D^{3/2}_{M'h}.
\label{eq:helicity_density}
\end{equation}
Here $N$ is the total number of decays in the ensemble, $\dd\Omega^*=\sin\theta^*\,\dd\theta^*\,\dd\phi^*$, and $\int\dd\Omega^*\,W=1$. This is the spin-$3/2$ case of the general two-body distribution in Ref.~\cite{Chung:1971}. Appendix~\ref{app:helicity_rotation} gives the normalization check. Orthogonality of the daughter helicity states makes their sum incoherent. Interference between parent spin projections is retained through the off-diagonal elements of $\rho_{MM'}$.

\subsection{Projection-operator interpretation}\label{sec:projection_interpretation}
Let $|\nh;h\rangle$ be the parent spin eigenstate of $J_n$ with eigenvalue $h$. In the Wigner convention of Eq.~\eqref{eq:helicity_amplitude}, its components in the original basis are $D^J_{Mh}=\langle J,M|\nh;h\rangle$. The sum over parent projections in Eq.~\eqref{eq:helicity_density} then gives
\begin{equation}
W(\nh)=\frac1\pi\sum_{h=\pm1/2}w_h\langle\nh;h|\rho|\nh;h\rangle,
\qquad w_{\pm1/2}=\frac{1\pm\alpha}{2},
\label{eq:filter}
\end{equation}
where $\alpha\equiv w_{+1/2}-w_{-1/2}$ is the decay helicity asymmetry parameter for the normalized amplitudes~\cite{Zhang:2024omega}. The diagonal matrix elements in the rotated basis are the parent spin-projection probabilities along $\nh$~\cite{Zhao:2022,Zhang:2024omega}. Angular-momentum conservation along the daughter momentum selects $m_n=h=\pm1/2$. The Wigner rotation relates these projections to the original parent basis, which includes $M=\pm3/2$.

Parity conservation gives equal helicity magnitudes~\cite{Zhang:2024omega}, so $\alpha=0$ and $w_{\pm1/2}=1/2$. The equal-weight sum selects the combined $|m_n|=1/2$ spin subspace. Its orthogonal projector is the complement of Eq.~\eqref{eq:alignment_projector},
\begin{equation}
\Pi_{\lvert m\rvert=1/2}(\nh)=I_4-\Pi_{3/2}(\nh)
=\tfrac12\bigl(\tfrac94I_4-J_n^2\bigr).
\end{equation}
The expectation value of this projector is $1-\rhoh(\nh)$. With Eq.~\eqref{eq:rho32}, the angular distribution becomes
\begin{equation}
W(\nh)=\frac1{2\pi}\Tr[\rho\Pi_{\lvert m\rvert=1/2}(\nh)]
=\frac1{4\pi}\bigl[1-T_{ij}n_in_j\bigr].
\label{eq:Wstrong_tensor}
\end{equation}
Equation~\eqref{eq:Wstrong_tensor} is the Cartesian form of the parity-conserving angular distribution~\cite{Zhang:2024}. Equivalently, $W(\nh)=\rho_{1/2}(\nh)/(2\pi)$, so the daughter angular density is proportional to the combined $|m_n|=1/2$ parent population along its emission direction. Equal helicity weights cancel the vector and octupole contributions, leaving the quadrupole polarization tensor as the only spin-dependent term.
\subsection{Full angular distribution and polar projection}
Let $u=\cos\theta^*$ and let $P_2(u)=(3u^2-1)/2$ be the second-order Legendre polynomial. The symmetry and tracelessness of $T_{ij}$ give the angular decomposition of the tensor contraction in Eq.~\eqref{eq:Wstrong_tensor},
\begin{equation}
\begin{aligned}
T_{ij}n_in_j={}&T_{zz}P_2(u)
+\sin2\theta^*\bigl(T_{xz}\cos\phi^*+T_{yz}\sin\phi^*\bigr)\\
&+\tfrac12(T_{xx}-T_{yy})\sin^2\theta^*\cos2\phi^*\\
&+T_{xy}\sin^2\theta^*\sin2\phi^*.
\end{aligned}
\label{eq:five_angular_structures}
\end{equation}
In the measured decay angles, Eq.~\eqref{eq:Wstrong_tensor} reads
\[
\frac1N\frac{\dd^2 N}{\dd\cos\theta^*\,\dd\phi^*}
=\frac1{4\pi}\bigl(1-T_{ij}n_in_j\bigr).
\]
These five structures reproduce the parity-conserving angular distribution of Ref.~\cite{Zhang:2024}. A two-dimensional angular analysis can determine $T_{zz}$, $T_{xz}$, $T_{yz}$, $T_{xx}-T_{yy}$, and $T_{xy}$ once detector response and reference-axis effects are accounted for. The vector and octupole moments require additional observables.

Integration over the full daughter azimuth removes the $\phi^*$-dependent terms. In Eq.~\eqref{eq:helicity_density}, the identity $\int_0^{2\pi}\dd\phi^*\,e^{\ii(M-M')\phi^*}=2\pi\delta_{MM'}$ leaves only the diagonal parent populations in the $J_z$ basis. With $\rhoh$ denoting $\rhoh(\hat{\bm z})$ along the selected quantization axis, the normalized polar probability density is
\begin{equation}
\begin{aligned}
\frac1N\frac{\dd N}{\dd\cos\theta^*}
&=\frac34\rhoh\sin^2\theta^*+\frac14(1-\rhoh)(1+3\cos^2\theta^*)\\
&=\frac14\bigl[(1+2\rhoh)+3(1-2\rhoh)\cos^2\theta^*\bigr].
\end{aligned}
\label{eq:Wstrong}
\end{equation}
The first line weights the normalized $|M|=3/2$ and $|M|=1/2$ angular shapes by their respective populations. The second line gives the fitting form for $\rhoh$, in agreement with Ref.~\cite{Zhang:2024}. In terms of the longitudinal tensor polarization in Eq.~\eqref{eq:longitudinal_alignment}, the equivalent Legendre form is
\begin{equation}
f(u)\equiv\frac1N\frac{\dd N}{\dd u}=\tfrac12[1-T_{zz}P_2(u)],\qquad T_{zz}=2\rhoh-1.
\label{eq:strong_legendre}
\end{equation}
The polar density is uniform for $T_{zz}=0$. Positive $T_{zz}$ favors emission perpendicular to the quantization axis, and negative $T_{zz}$ favors emission along it.

\subsection{Parity-violating decays}\label{sec:parity_violating}
For a parity-violating decay such as $\Omega^-\to\Lambda K^-$, the two helicity amplitudes can have unequal magnitudes, allowing $\alpha\ne0$. Let $\Pi_{\pm1/2}(\nh)=|\nh;\pm1/2\rangle\langle\nh;\pm1/2|$ denote the individual helicity projectors, with $\Pi_{\lvert m\rvert=1/2}=\Pi_{+1/2}+\Pi_{-1/2}$ the combined projector of Sec.~\ref{sec:projection_interpretation}. Their difference $\Delta\Pi_n\equiv\Pi_{+1/2}(\nh)-\Pi_{-1/2}(\nh)$ and its expectation value are
\begin{equation}
\begin{aligned}
\Delta\Pi_n&=\tfrac94 J_n-J_n^3,\\
\Tr(\rho\Delta\Pi_n)&=\tfrac15P_in_i-R_{ijk}n_in_jn_k.
\end{aligned}
\label{eq:helicity_projector_difference}
\end{equation}
The spectral derivation is given in Appendix~\ref{app:odd_multipoles}. Inserting the sum and difference of the helicity projectors into Eq.~\eqref{eq:filter} gives the normalized angular distribution for unobserved daughter spin,
\begin{equation}
\frac1N\frac{\dd N}{\dd\Omega^*}=W(\nh)=\frac1{4\pi}
\Bigl[1-T_{ij}n_in_j+\alpha\bigl(\tfrac25P_in_i-2R_{ijk}n_in_jn_k\bigr)\Bigr].
\label{eq:Wtensor}
\end{equation}
This Cartesian expression reproduces the angular distribution derived for $\Omega^-\to\Lambda K^-$ in Ref.~\cite{Zhang:2024omega}. The quadrupole term is independent of $\alpha$. The vector and octupole terms are proportional to $\alpha$ and change sign under $\nh\to-\nh$. Thus, sensitivity to these odd-rank moments in the daughter directions requires $\alpha\ne0$. Setting $\alpha=0$ recovers Eq.~\eqref{eq:Wstrong_tensor}.

Integration over the full daughter azimuth gives the polar distribution
\begin{equation}
\begin{aligned}
\frac1N\frac{\dd N}{\dd\cos\theta^*}
=\frac12\Bigl[&1-T_{zz}P_2(\cos\theta^*)
+\tfrac25\alpha P_zP_1(\cos\theta^*)\\
&-2\alpha R_{zzz}P_3(\cos\theta^*)\Bigr].
\end{aligned}
\label{eq:Wpol}
\end{equation}
Here $P_\ell$ denotes the Legendre polynomial of order $\ell$ and $T_{zz}=2\rhoh-1$ for the selected quantization axis. The polar distribution agrees with Ref.~\cite{Zhang:2024}. The three Legendre terms isolate the longitudinal moments $P_z$, $T_{zz}$, and $R_{zzz}$ through their orthogonality, with the odd moments accessible for nonzero $\alpha$.

If the daughter spin is analyzed, the two helicity rates $W_\pm(\nh)$ can be distinguished. With $E(\nh)=1-T_{ij}n_in_j$ and $O(\nh)=2P_in_i/5-2R_{ijk}n_in_jn_k$, the normalized daughter polarization along its momentum is
\begin{equation}
\mathcal P_b(\nh)\equiv\frac{W_+(\nh)-W_-(\nh)}{W_+(\nh)+W_-(\nh)}
=\frac{\alpha E(\nh)+O(\nh)}{E(\nh)+\alpha O(\nh)}.
\label{eq:daughter_longitudinal_polarization}
\end{equation}
Equation~\eqref{eq:daughter_longitudinal_polarization} is equivalent to the longitudinal daughter polarization in Ref.~\cite{Zhang:2024omega}. The ratio is defined for directions with nonzero decay rate and remains sensitive to the odd-rank moments even for $\alpha=0$. In the $\Lam\to pK^-$ application considered here, the proton spin is unobserved and the daughter angular distribution probes the quadrupole alone.

\section{Event-plane resolution}\label{sec:ep}
In heavy-ion collisions, the finite resolution of the reconstructed event
plane affects the extraction of spin alignment along the orbital angular
momentum axis. We examine how the quadrupole polarization tensor transforms
under rotations of the reference axes and derive the scalar event-plane
resolution correction for the combined $|m|=3/2$ population $\rho_{3/2}$ of
spin-$3/2$ baryons.

\subsection{Reference axes and the rotation model}
\begin{figure}[!htbp]
\centering
\includegraphics[width=0.68\linewidth]{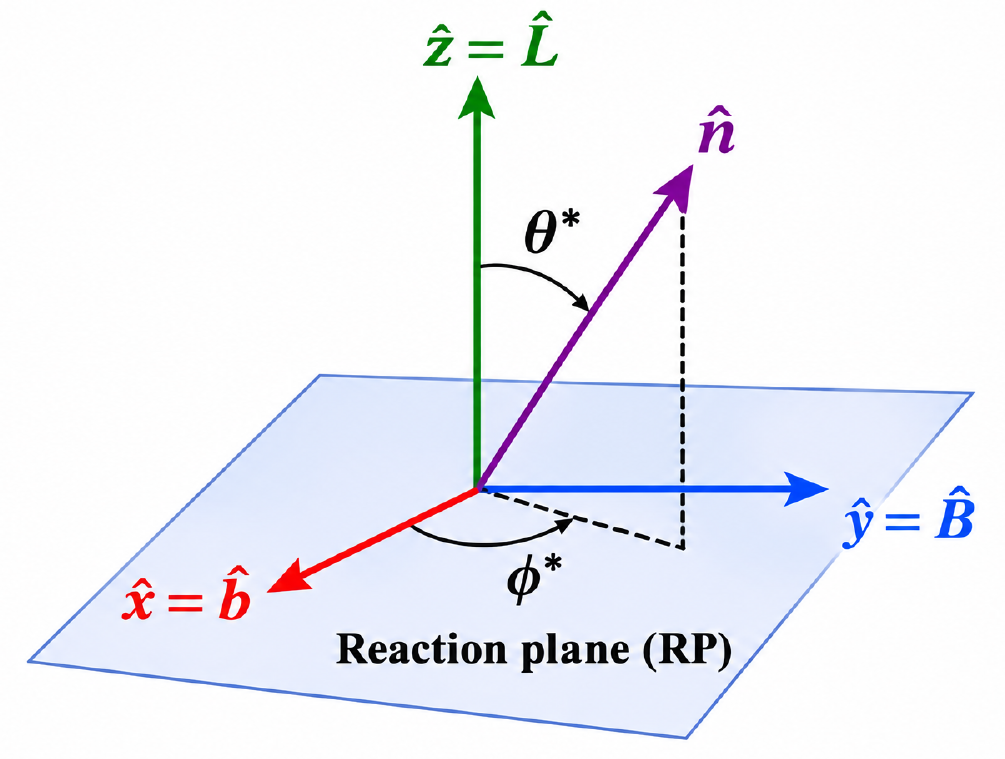}
\caption{Reference axes and decay angles in the baryon rest frame. The reaction plane is spanned by the impact-parameter direction $\bh$ and the beam direction $\Bh$. Its normal $\Lh=\bh\times\Bh$ defines the spin quantization axis. The polar angle $\theta^*$ of the daughter proton direction $\nh$ is measured from $\Lh$, and the azimuthal angle $\phi^*$ is measured from $\bh$ in the reaction plane.}
\label{fig:ep_geometry}
\end{figure}

We choose a right-handed orthonormal triad in the baryon rest frame, $\hat{\bm x}=\bh$, $\hat{\bm y}=\Bh$, and $\hat{\bm z}=\Lh$, where $\bh$ and $\Bh$ are the impact-parameter and beam directions, respectively, and $\Lh=\bh\times\Bh$ defines the reaction-plane normal. Our axis labels differ from those in Refs.~\cite{TTZ:2018,Wilks:2026}. Figure~\ref{fig:ep_geometry} shows the reference axes and decay angles.

Let $\Psi_{\rm RP}$ and $\Psi_{\rm EP}$ denote the reaction-plane and reconstructed event-plane azimuths in the collision frame. We model the angular error $\Delta=\Psi_{\rm EP}-\Psi_{\rm RP}$ as a rigid rotation of the reference axes about the beam axis in the baryon rest frame. The reconstructed axes are
\begin{equation}
\begin{aligned}
\hat{\bm x}'&=\hat{\bm x}\cos\Delta-\hat{\bm z}\sin\Delta,\\
\hat{\bm y}'&=\hat{\bm y},\\
\hat{\bm z}'&=\hat{\bm z}\cos\Delta+\hat{\bm x}\sin\Delta.
\end{aligned}
\label{eq:ep_axes}
\end{equation}
We assign the reference directions in common Cartesian coordinates defined by a rotationless boost. Constructing the axes from separately Lorentz-transformed reference vectors can give a different transformation.

The rows of $\mathsf R$ specify the primed axes. The quadrupole tensor transforms as
\begin{equation}
\mathsf R(\Delta)=
\begin{pmatrix}
\cos\Delta&0&-\sin\Delta\\
0&1&0\\
\sin\Delta&0&\cos\Delta
\end{pmatrix},
\qquad T'=\mathsf R T\mathsf R^{\mathsf T}.
\label{eq:ep_tensor_rotation}
\end{equation}
The quadrupole projections along the reconstructed normal and the beam are
\begin{equation}
\begin{aligned}
T'_{zz}&=T_{zz}\cos^2\Delta+T_{xx}\sin^2\Delta+T_{xz}\sin 2\Delta,\\
T'_{yy}&=T_{yy}.
\end{aligned}
\label{eq:ep_single_rotation}
\end{equation}
The reconstructed alignment $\rhoh(\hat{\bm z}')=\tfrac12(1+T'_{zz})$ therefore samples a mixture of quadrupole components. The beam-axis alignment $\rhoh(\Bh)=\tfrac12(1+T_{yy})$ is invariant under this rotation.

\subsection{Averaging over plane errors}
Following Ref.~\cite{TTZ:2018}, we characterize the event-plane angular error by the second-harmonic resolution,
\begin{equation}
R_{\rm EP}\equiv\expv{\cos 2\Delta}.
\label{eq:ep_resolution_moments}
\end{equation}
For a symmetric distribution of angular deviations about zero, $\expv{\sin 2\Delta}=0$. Assuming that the quadrupole tensor and the event-plane error factorize within the selected candidate-weighted ensemble, averaging Eq.~\eqref{eq:ep_single_rotation} gives
\begin{equation}
\begin{aligned}
T_{zz}^{\rm obs}&=\frac{1+R_{\rm EP}}{2}T_{zz}+\frac{1-R_{\rm EP}}{2}T_{xx}\\
&=R_{\rm EP}T_{zz}-\frac{1-R_{\rm EP}}{2}T_{yy},
\end{aligned}
\label{eq:obslaw}
\end{equation}
where the second equality follows from tracelessness. Here $T_{zz}^{\rm obs}$ is the mean projection along the reconstructed normal, and the unprimed components are the mean tensor components in the reaction-plane basis.

\subsection{Scalar correction}
Under the averaging assumptions above, the scalar correction follows from Eq.~\eqref{eq:obslaw} when the two diagonal quadrupole components transverse to the quantization axis are equal, $T_{xx}=T_{yy}$. Tracelessness then gives $T_{xx}=T_{yy}=-T_{zz}/2$, so that
\[
T_{zz}^{\rm obs}=\frac{1+3R_{\rm EP}}{4}T_{zz}.
\]
Let $\rhoh$ and $\rhoh^{\rm obs}$ denote the alignments along the reaction-plane and reconstructed event-plane normals, respectively. Equation~\eqref{eq:rho32} gives $T_{zz}=2\rhoh-1$ and $T_{zz}^{\rm obs}=2\rhoh^{\rm obs}-1$. For $1+3R_{\rm EP}\ne0$, the corrected alignment is
\begin{equation}
\rhoh^{\rm corr}-\tfrac12
=\frac{4}{1+3R_{\rm EP}}\bigl(\rhoh^{\rm obs}-\tfrac12\bigr).
\label{eq:corrA}
\end{equation}
Under these conditions, $\rhoh^{\rm corr}=\rhoh$. The correction factor agrees with the spin-1 result of Tang et al.~\cite{TTZ:2018} because both alignment observables transform through a rank-two tensor. The unpolarized reference populations are $1/2$ for $\rhoh$ and $1/3$ for the spin-1 observable $\rho_{00}$.

\section{Monte Carlo simulation and numerical results}\label{sec:monte_carlo}

\subsection{Simulation setup}\label{sec:mc_methodology}
The $\Lam\to pK^-$ decays were simulated in the parent rest frame with full angular acceptance. The spin quantization axis is the true normal $\Lh$ to the reaction plane. We consider an axially symmetric spin state. The four spin substates along $\Lh$ are populated incoherently and the populations of $+m$ and $-m$ are kept equal to ensure that there is no net vector polarization. In the ordered basis of Sec.~\ref{sec:rho} this state is
\begin{equation}
\rho^{\rm inj}=\frac12\operatorname{diag}\!\left(\rhoh^{\rm inj},1-\rhoh^{\rm inj},
1-\rhoh^{\rm inj},\rhoh^{\rm inj}\right).
\label{eq:rho_inj}
\end{equation}
Here $\rhoh^{\rm inj}$ is the combined population of the two $|m|=3/2$ substates, so each of them carries $\rhoh^{\rm inj}/2$. For the state in Eq.~\eqref{eq:rho_inj}, $\rhoh^{\rm inj}=1/2$ gives equal populations of all four substates. A value above $1/2$ means that the $|m|=3/2$ substates are over-populated, and a value below $1/2$ means that the $|m|=1/2$ substates are. The vector and octupole moments vanish, and the quadrupole is diagonal with $T_{zz}=2\rhoh^{\rm inj}-1$ and $T_{xx}=T_{yy}=-T_{zz}/2$. The state is therefore symmetric about $\Lh$, for which the scalar correction in Eq.~\eqref{eq:corrA} is exact. We take $\rhoh^{\rm inj}=0.20$, $0.35$, $0.50$, $0.65$ and $0.80$, and generate $N_{\rm MC}=5$~million decays for each value. The decay directions follow from the helicity amplitudes of Sec.~\ref{sec:decay} and the polar distribution of each sample is fitted to Eq.~\eqref{eq:Wstrong} by binned maximum likelihood in 50 equal bins. The fit uses exact bin integrals and treats the alignment as the single free parameter, with the total yield fixed to the sample size. Appendix~\ref{app:mc} gives the fit diagnostics.

In a realistic experiment, the reaction plane is not known exactly. It is estimated from the azimuthal distribution of the produced particles, and the finite number of particles gives the estimated plane an angular error $\Delta$. As in Sec.~\ref{sec:ep}, we model this as a rotation of the reference axes about the beam direction by $\Delta$, Eq.~\eqref{eq:ep_axes}. The beam axis is kept unchanged, and the plane normal is tilted within the transverse plane. For a decay with polar cosine $u$ and azimuth $\phi^*$ with respect to the true axis, the polar cosine with respect to the reconstructed axis is
\begin{equation}
u_{\rm obs}=\nh\cdot\hat{\bm z}'=u\cos\Delta+\sqrt{1-u^2}\cos\phi^*\sin\Delta.
\label{eq:u_obs}
\end{equation}
The error $\Delta$ is drawn independently of the spin state and of the decay.

To generate $\Delta$ we use the Gaussian flow-vector model~\cite{VZ:1996,PV:1998,TTZ:2018}. The measured second-harmonic flow vector is the true signal, of strength $\chi_{\rm EP}$ along the reaction-plane direction, plus Gaussian noise: $(Q_1,Q_2)=(\chi_{\rm EP}+G_1,G_2)$, where $G_1$ and $G_2$ are independent standard normal variables. The second-harmonic plane error is the angle of this vector, $2\Delta=\operatorname{atan2}(Q_2,Q_1)$. The resolution is then
\begin{equation}
R_{\rm EP}(\chi_{\rm EP})=\expv{\cos2\Delta}=\sqrt{\frac{\pi}{8}}\,\chi_{\rm EP}\,e^{-\chi_{\rm EP}^2/4}
\left[I_0\!\left(\frac{\chi_{\rm EP}^2}{4}\right)+I_1\!\left(\frac{\chi_{\rm EP}^2}{4}\right)\right],
\label{eq:REP_chi}
\end{equation}
where $I_0$ and $I_1$ are modified Bessel functions of the first kind. A large $\chi_{\rm EP}$ means a precisely determined plane. For $\chi_{\rm EP}\to0$ the measured vector carries no information about the plane.

We use $R_{\rm EP}=0$, $0.1$, $0.3$, $0.5$, $0.6$, $0.8$, $0.9$ and $1$ for each injected alignment. The two endpoints are limiting cases. $R_{\rm EP}=0$ is a plane with no information, with $\Delta$ uniform modulo $\pi$, and $R_{\rm EP}=1$ is a perfect plane, $\Delta=0$. For each resolution, the true-axis and reconstructed-axis distributions are evaluated on the same decays, so the comparison between them isolates the effect of the smearing. We denote the true-axis fit by $\rhoh^{\rm rec}$, the reconstructed-axis fit by $\rhoh^{\rm obs}$, and the scalar-corrected value by $\rhoh^{\rm corr}$.\footnote{The labels \emph{expected} and \emph{reconstructed} in Figs.~\ref{fig:resolution_closure} and~\ref{fig:spin1_spin32_comparison} denote true-axis fits and scalar-corrected values, respectively. For spin $3/2$ these are $\rhoh^{\rm rec}$ and $\rhoh^{\rm corr}$. The label \emph{measured axis} in Fig.~\ref{fig:event_plane_smearing} denotes the reconstructed event-plane axis.}

\subsection{Decay angular distributions and spin alignment}\label{sec:mc_decay}

\begin{figure}[!htbp]
\centering
\raisebox{-\height}{\includegraphics[width=0.485\linewidth]{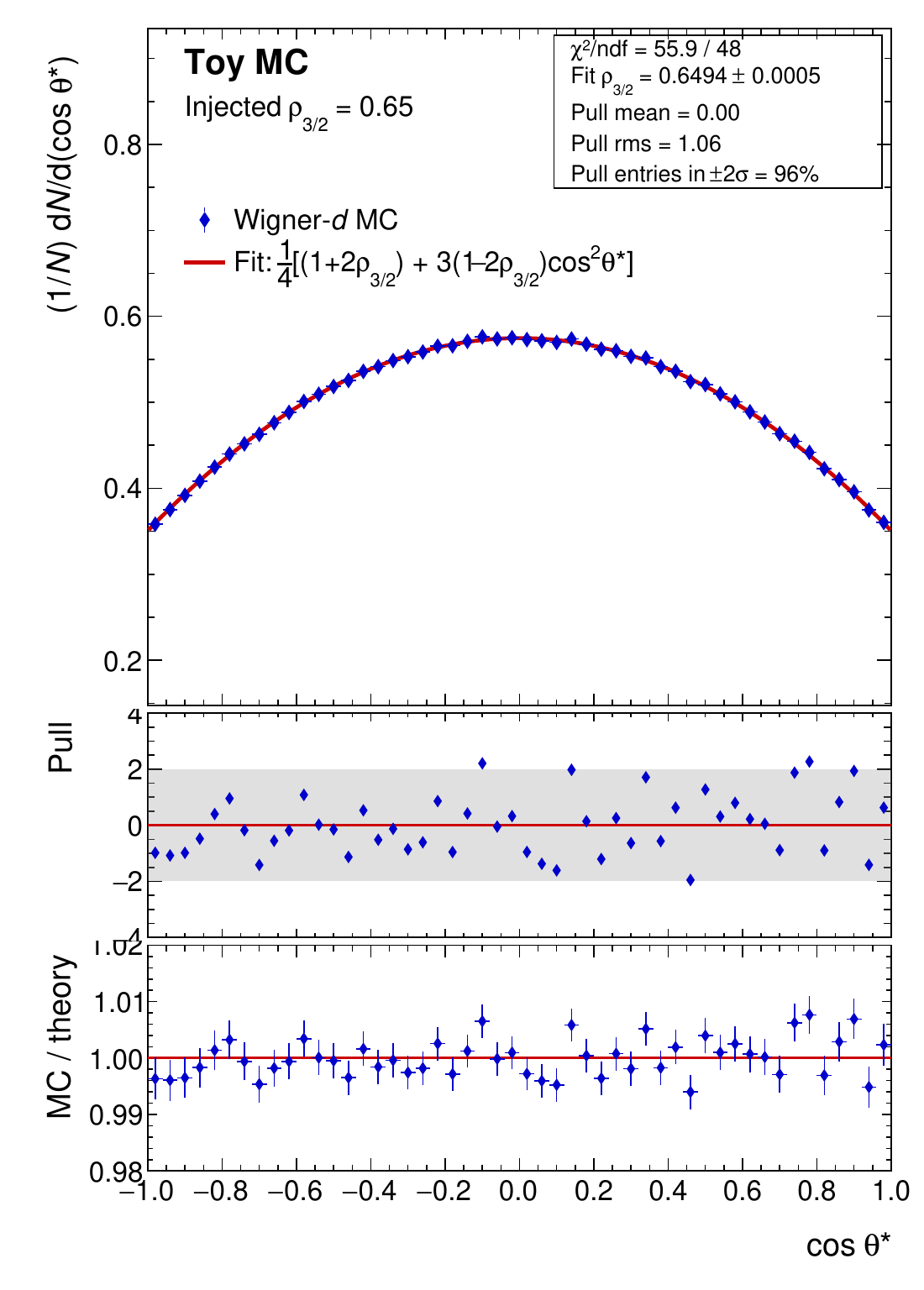}}\hfill
\raisebox{-\height}{\includegraphics[width=0.485\linewidth]{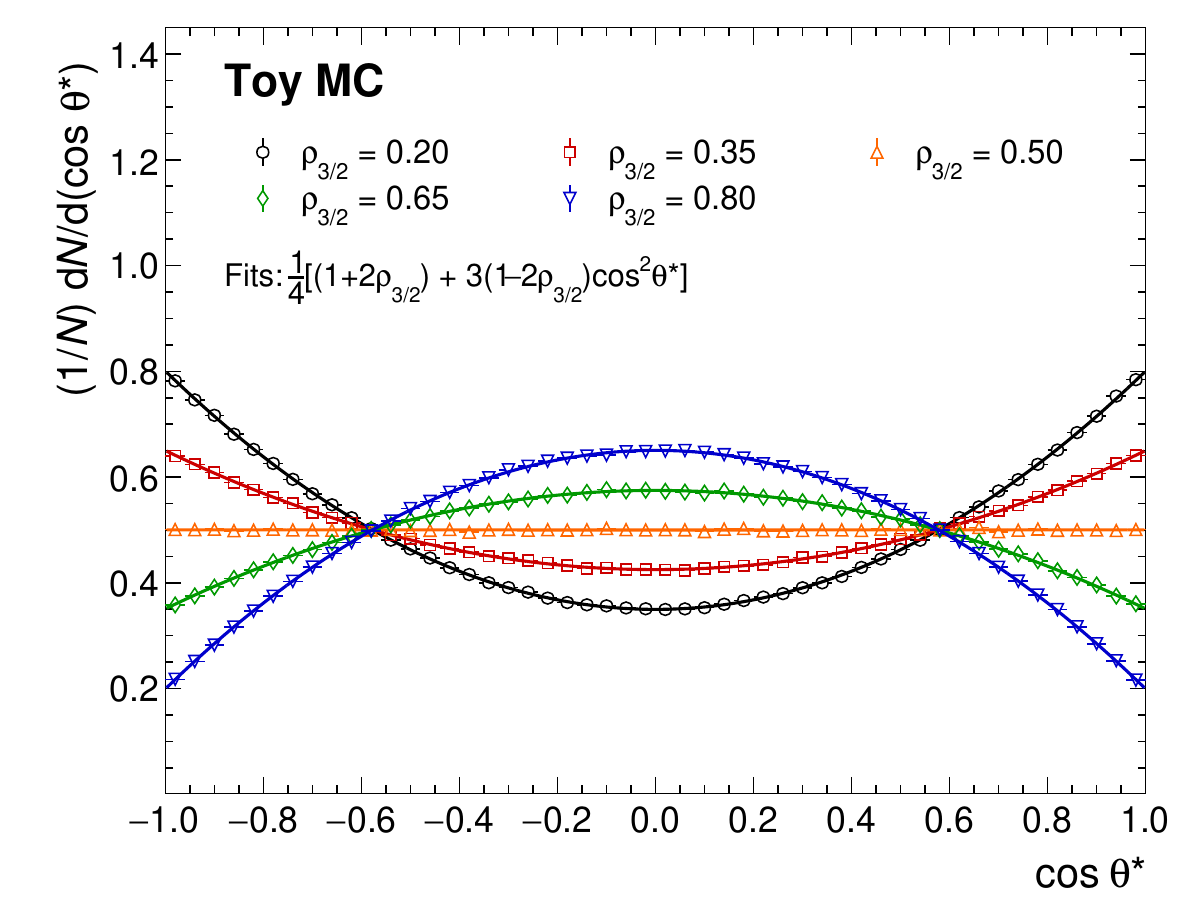}}
\caption{Polar distribution of the decay proton in the $\Lam$ rest frame, with respect to the reaction-plane normal. The left panel shows a sample with $\rhoh^{\rm inj}=0.65$ and its fit to Eq.~\eqref{eq:Wstrong}. The denominator of the ratio labeled \emph{MC / theory} is the fitted curve. The right panel shows five injected alignments with their fits.}
\label{fig:mc_polar_distributions}
\end{figure}

Figure~\ref{fig:mc_polar_distributions} shows how the proton polar angular distribution relative to the reaction-plane normal depends on the spin-substate populations of the parent baryon. When the population is confined to the $|m|=3/2$ sector, the distribution is proportional to $\sin^2\theta^*$ and vanishes along the quantization axis. When the population is confined to the $|m|=1/2$ sector, the distribution is proportional to $1+3\cos^2\theta^*$ and peaks along that axis. The simulated distribution combines these two contributions with weights $\rhoh$ and $1-\rhoh$, as in Eq.~\eqref{eq:Wstrong}.

The left panel shows the simulated angular distribution for $\rhoh^{\rm inj}=0.65$ along with the fit. The fitted value, $\rhoh^{\rm rec}=0.6494\pm0.0005$, agrees with the input within statistical uncertainties, with $\chi^2/\mathrm{ndf}=55.9/48$. The pulls fluctuate around zero, and the ratio of the simulated distribution to the fitted curve is consistent with unity.

The right panel compares the angular distributions for five input alignment values. The proton emission is enhanced perpendicular to the quantization axis for $\rhoh^{\rm inj}>1/2$, along the axis for $\rhoh^{\rm inj}<1/2$, and is isotropic for $\rhoh^{\rm inj}=1/2$. The densities at the poles and the equator are $1-\rhoh$ and $(1+2\rhoh)/4$, respectively. All distributions intersect at $\cos\theta^*=\pm1/\sqrt{3}$, where the quadrupole term in Eq.~\eqref{eq:strong_legendre} vanishes. The angular dependence is thus entirely governed by the quadrupole component $T_{zz}=2\rhoh-1$. For the injected diagonal spin density matrices, the azimuthal distribution is uniform, and the polar distribution fully characterizes the alignment.

\begin{figure}[!htbp]
\centering
\includegraphics[width=0.60\linewidth]{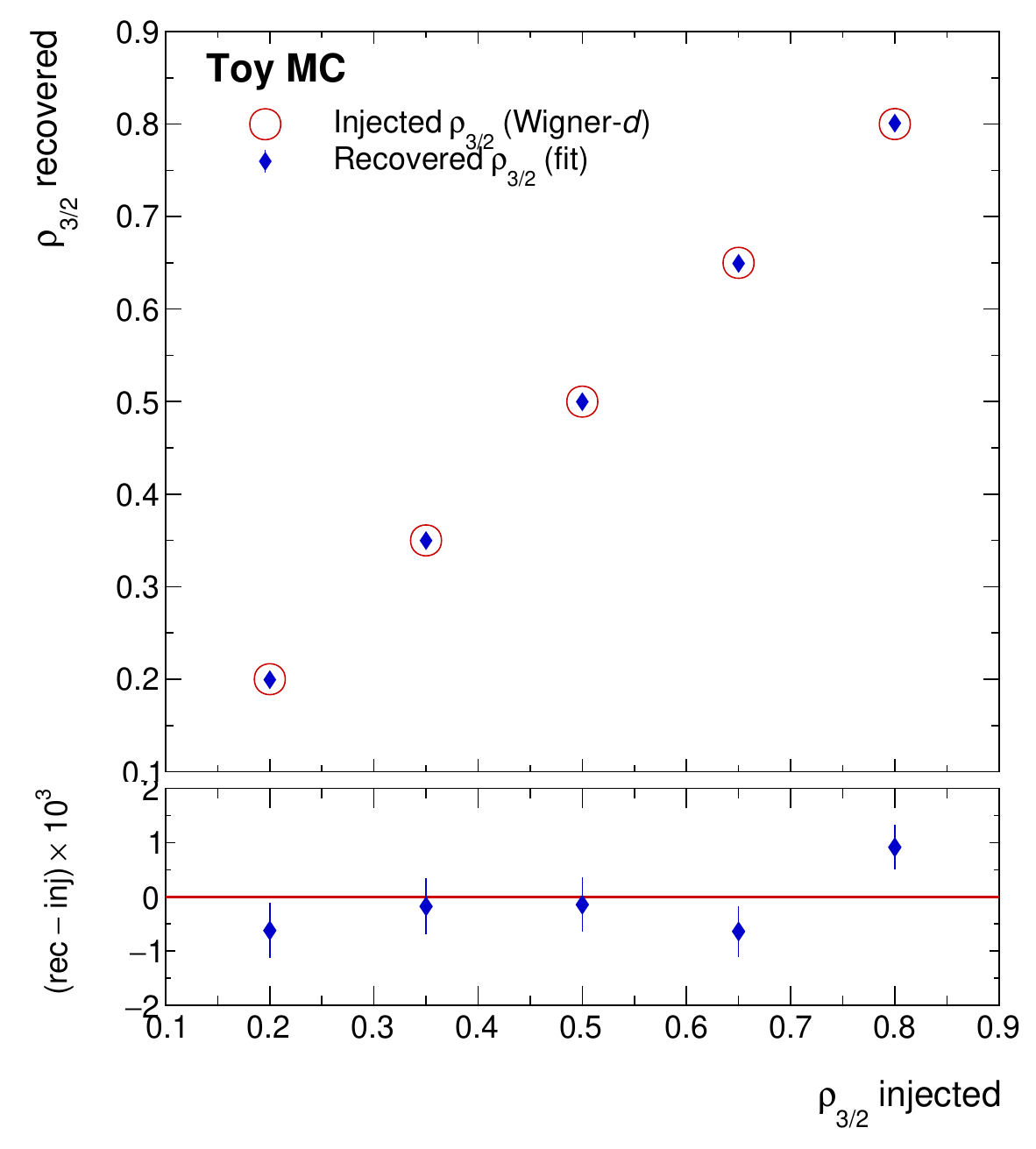}
\caption{Reconstructed (from the fit) alignment $\rhoh^{\rm rec}$ versus injected alignment $\rhoh^{\rm inj}$, with respect to the reaction-plane normal. The lower panel shows the difference in units of $10^{-3}$. Error bars are one statistical standard deviation. Each sample contains 5~million decays.}
\label{fig:alignment_recovery}
\end{figure}

As shown in Fig.~\ref{fig:alignment_recovery}, the true-axis fits recover the injected values from $0.20$ to $0.80$ within statistical uncertainties. The decay generator uses the Wigner $d$-functions of the helicity amplitudes. The agreement with fits to Eq.~\eqref{eq:Wstrong} provides a numerical consistency check of Sec.~\ref{sec:decay} and Appendix~\ref{app:decay}.

\subsection{Event-plane resolution and reconstruction}\label{sec:mc_resolution}
\begin{figure}[!htbp]
\centering
\raisebox{-\height}{\includegraphics[width=0.485\linewidth]{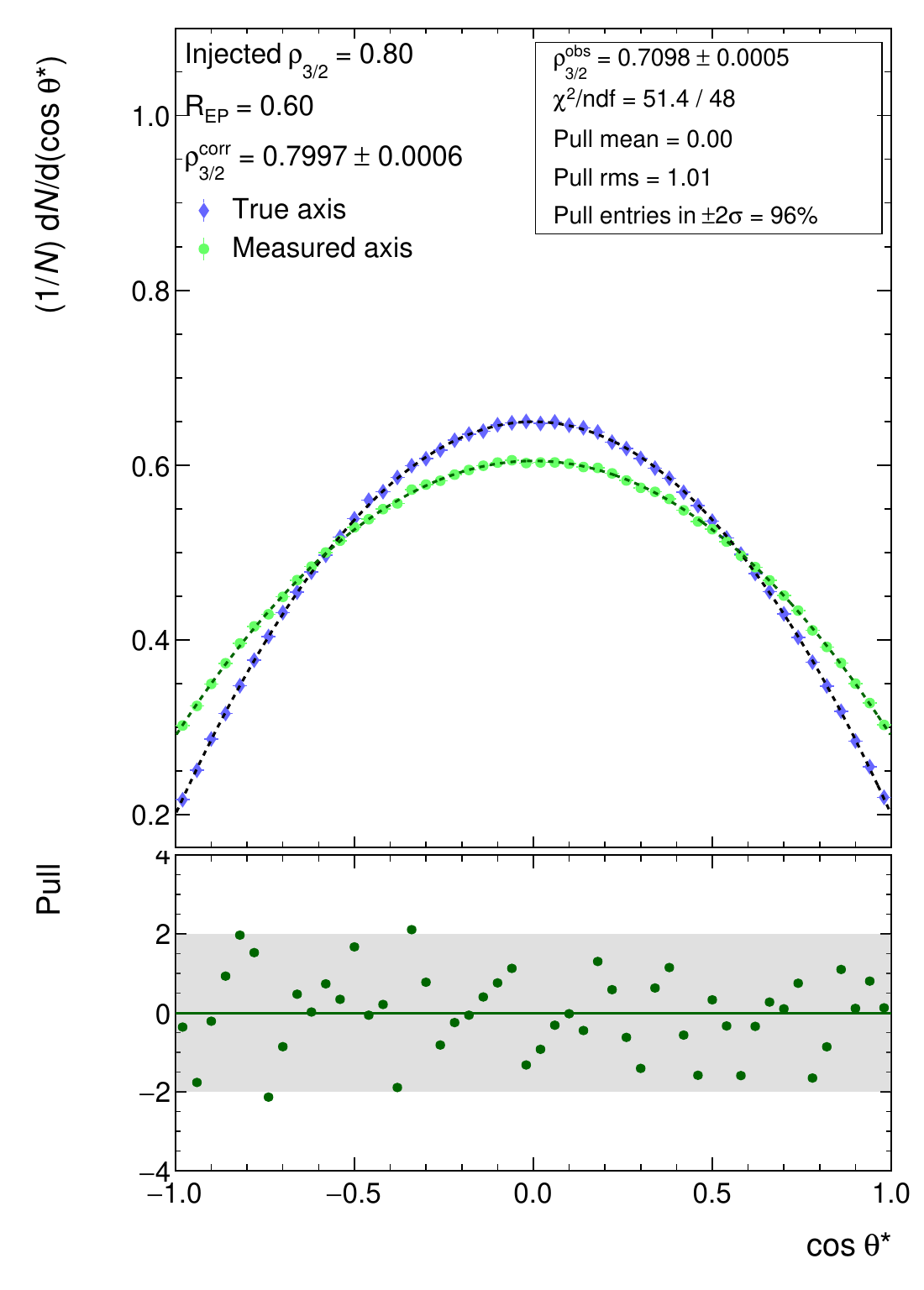}}\hfill
\raisebox{-\height}{\includegraphics[width=0.485\linewidth]{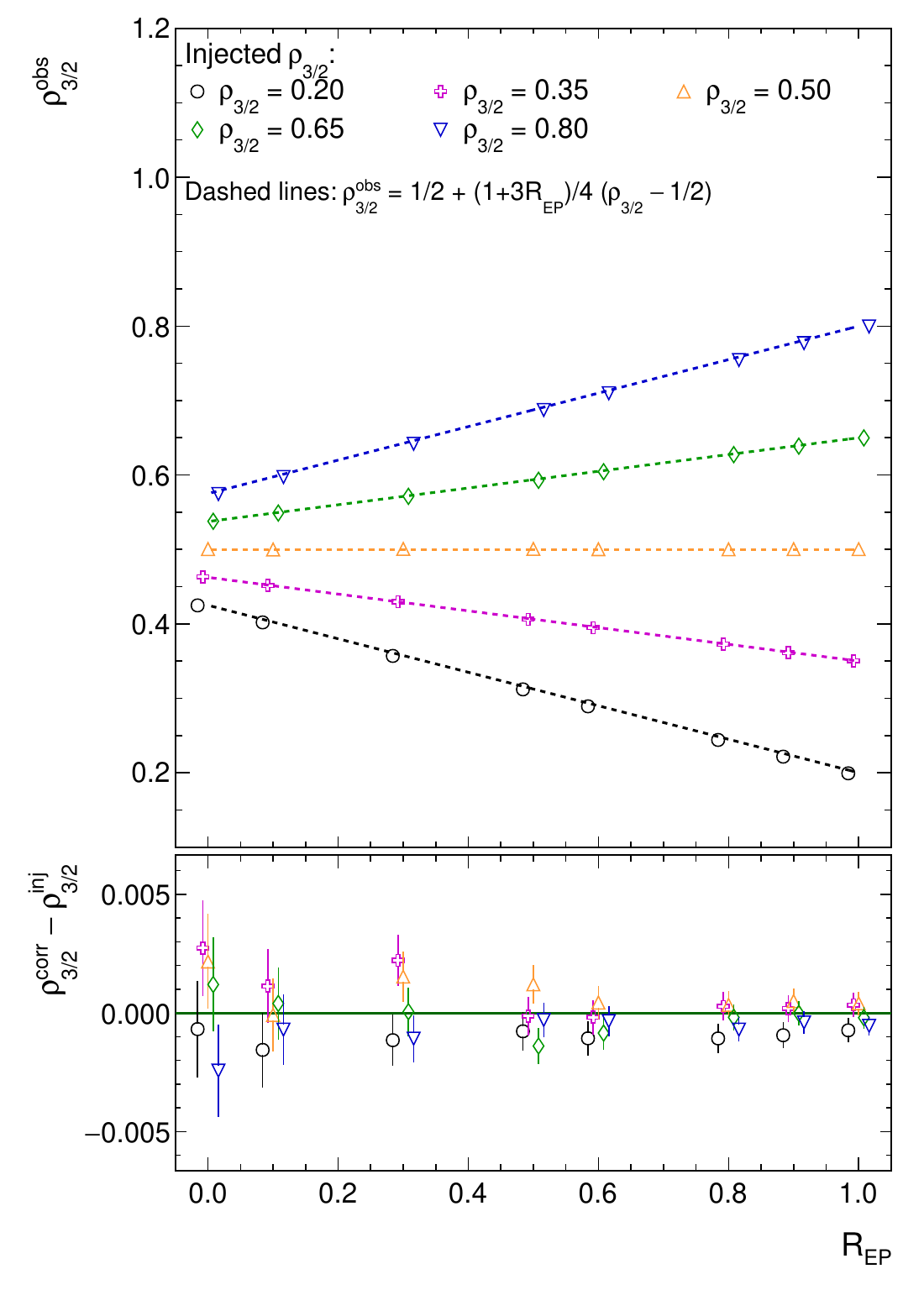}}
\caption{Effect of finite event-plane resolution on the $\Lam$ spin alignment. Left: polar distributions of the proton with respect to the reaction-plane normal and the reconstructed event-plane normal for $\rhoh^{\rm inj}=0.80$ and $R_{\rm EP}=0.60$, with fits; the lower panel shows the pulls of the reconstructed-axis fit. Right: $\rhoh^{\rm obs}$ versus $R_{\rm EP}$ for five injected alignments. The dashed lines are $\rhoh^{\rm obs}-1/2=(1+3R_{\rm EP})(\rhoh^{\rm inj}-1/2)/4$, and the lower panel shows the corrected minus the injected alignment. Error bars are statistical.}
\label{fig:event_plane_smearing}
\end{figure}

The effect of finite event-plane resolution, quantified by $R_{\rm EP}$, is investigated by introducing an angular deviation $\Delta$ between the reaction-plane normal and the reconstructed event-plane normal. The left panel of Fig.~\ref{fig:event_plane_smearing} compares the angular distributions relative to these two axes for $\rhoh^{\rm inj}=0.80$ and $R_{\rm EP}=0.60$, using the same simulated decays. The finite event-plane resolution reduces the observed anisotropy, increasing the density at the poles from $0.20$ to $0.29$ and decreasing it at the equator from $0.650$ to $0.605$. The crossing points at $\cos\theta^*=\pm1/\sqrt{3}$ remain unchanged, preserving the quadrupole character under rotation. The smeared distribution is described by Eq.~\eqref{eq:Wstrong}, but with a reduced alignment. The extracted value, $\rhoh^{\rm obs}=0.7098\pm0.0005$ ($\chi^2/\mathrm{ndf}=51.4/48$), agrees with the analytical prediction of $0.7100$.

The right panel shows the linear dependence of $\rhoh^{\rm obs}$ on $R_{\rm EP}$, consistent with $\rhoh^{\rm obs}-1/2=k(\rhoh^{\rm inj}-1/2)$, where $k=(1+3R_{\rm EP})/4$, as follows from Eq.~\eqref{eq:corrA}. For the simulated axially symmetric states, $T_{xx}=-T_{zz}/2$ and Eq.~\eqref{eq:obslaw} gives $T_{zz}^{\rm obs}=kT_{zz}$. At $R_{\rm EP}=1$ the observed deviation from $1/2$ equals the injected deviation. At $R_{\rm EP}=0$ one quarter of that deviation survives because rotation about the beam preserves the beam-axis quadrupole component. An unpolarized input remains at $1/2$ for every resolution.

\begin{figure}[!htbp]
\centering
\raisebox{-\height}{\includegraphics[width=0.485\linewidth]{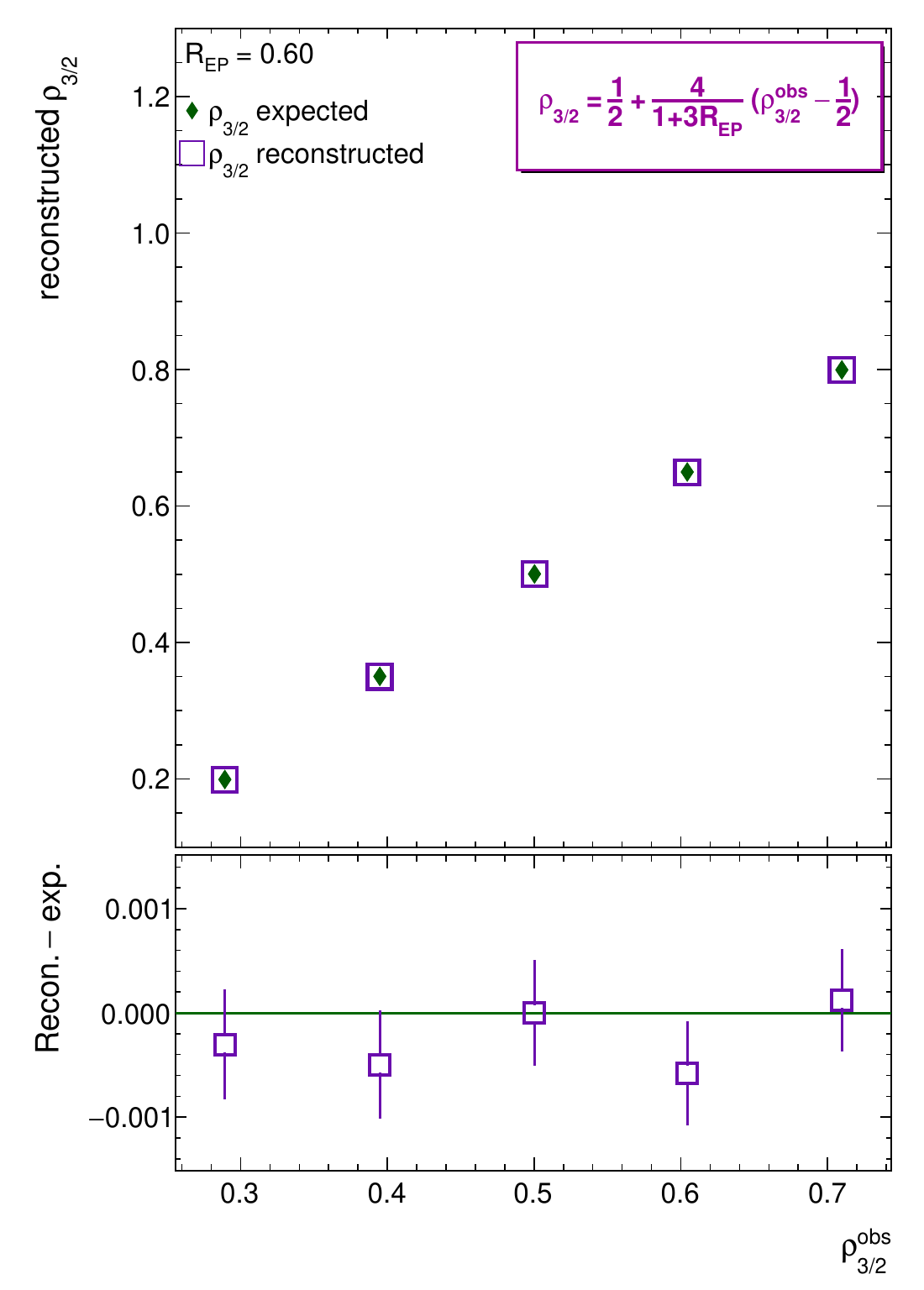}}\hfill
\raisebox{-\height}{\includegraphics[width=0.485\linewidth]{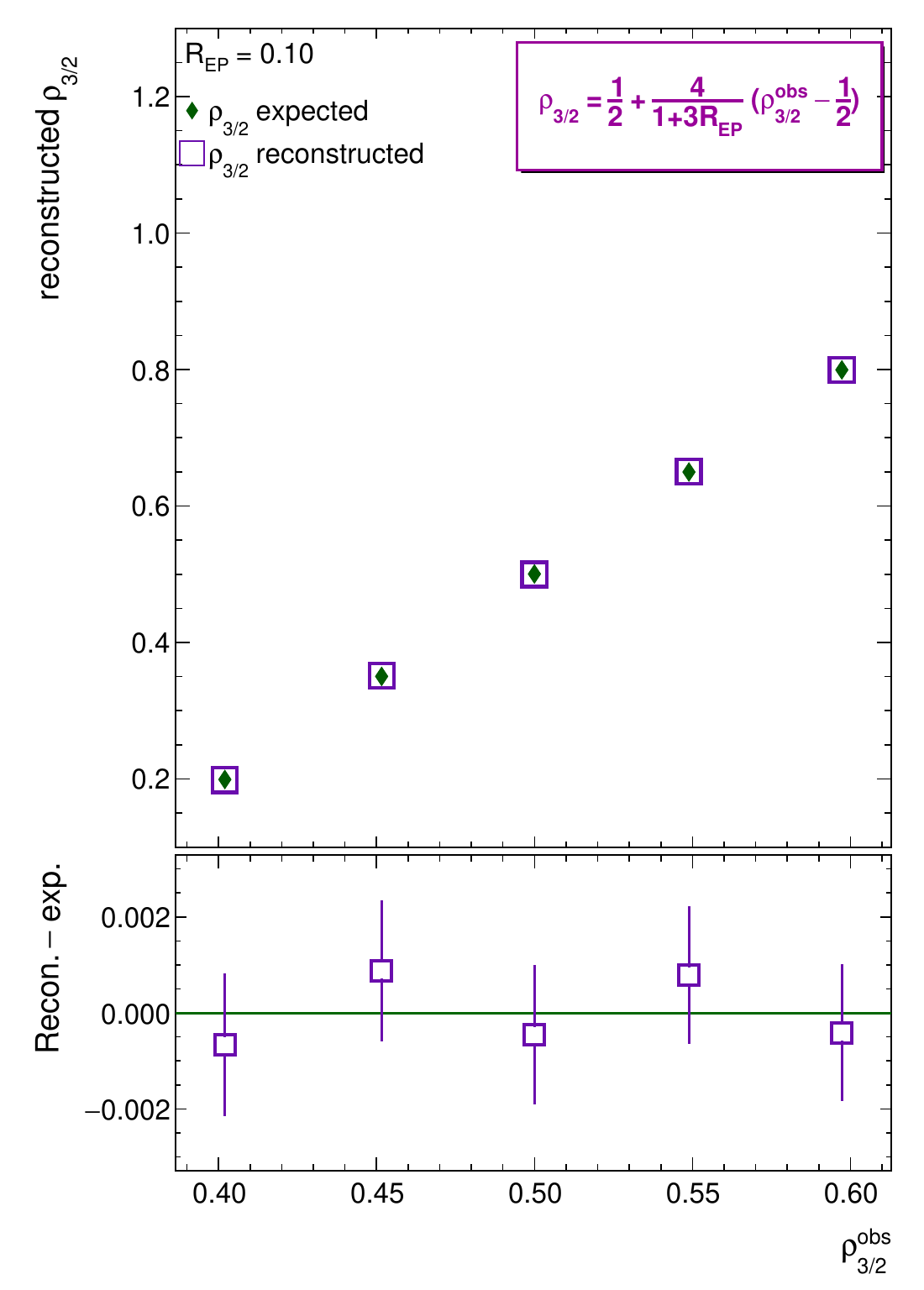}}
\caption{Closure test of the scalar correction in Eq.~\eqref{eq:corrA} at $R_{\rm EP}=0.60$ (left) and $R_{\rm EP}=0.10$ (right). The upper panels show true-axis fits $\rhoh^{\rm rec}$ (solid diamonds) and scalar-corrected values $\rhoh^{\rm corr}$ (open squares) versus the observed alignment $\rhoh^{\rm obs}$. The lower panels show the paired difference $\rhoh^{\rm corr}-\rhoh^{\rm rec}$. The same decays enter both estimates. Error bars represent statistical uncertainties.}
\label{fig:resolution_closure}
\end{figure}

Figure~\ref{fig:resolution_closure} compares the corrected alignment $\rhoh^{\rm corr}$, obtained using Eq.~\eqref{eq:corrA}, with the true-axis fit $\rhoh^{\rm rec}$. For $\rhoh^{\rm inj}=0.80$, the corrected values of $0.7997\pm0.0006$ and $0.7993\pm0.0015$ at $R_{\rm EP}=0.60$ and $0.10$, respectively, agree with the injected alignment. At fixed $R_{\rm EP}$, the correction amplifies the statistical uncertainty of $\rhoh^{\rm obs}$ by $1/k$.

\subsection{Comparison with spin-1 alignment}\label{sec:mc_spin1}
Under the rotation and averaging assumptions of Sec.~\ref{sec:ep}, the spin-1 and spin-$3/2$ alignment observables have the same scalar dilution factor for states that are axially symmetric about the reaction-plane normal. Both polar distributions have the form $\frac12[1+c\,P_2(\cos\theta^*)]$. For a spin-1 meson decaying into two spin-0 particles, $c=3(\rho_{00}-1/3)$, and the $m=0$ population $\rho_{00}$ weights the $\cos^2\theta^*$ contribution. For $\Lam\to pK^-$, $c=-2(\rhoh-1/2)$, and the $|m|=3/2$ population $\rhoh$ weights the $\sin^2\theta^*$ contribution. A rotation about the beam multiplies $c$ by $P_2(\cos\Delta)$ after averaging over the daughter azimuth. Averaging over the plane error then gives $k=\expv{P_2(\cos\Delta)}=(1+3R_{\rm EP})/4$ for either spin. The unpolarized values are $1/3$ and $1/2$, respectively, and the normalization of $c$ cancels in the ratio of observed to true deviations. Tang et al.'s spin-1 correction~\cite{TTZ:2018}, $\rho_{00}-1/3=[4/(1+3R_{\rm EP})](\rho_{00}^{\rm obs}-1/3)$, therefore has the same form as Eq.~\eqref{eq:corrA}. At $R_{\rm EP}=0$, one quarter of the deviation from the respective unpolarized value survives.

\begin{figure}[!htbp]
\centering
\includegraphics[width=0.99\linewidth]{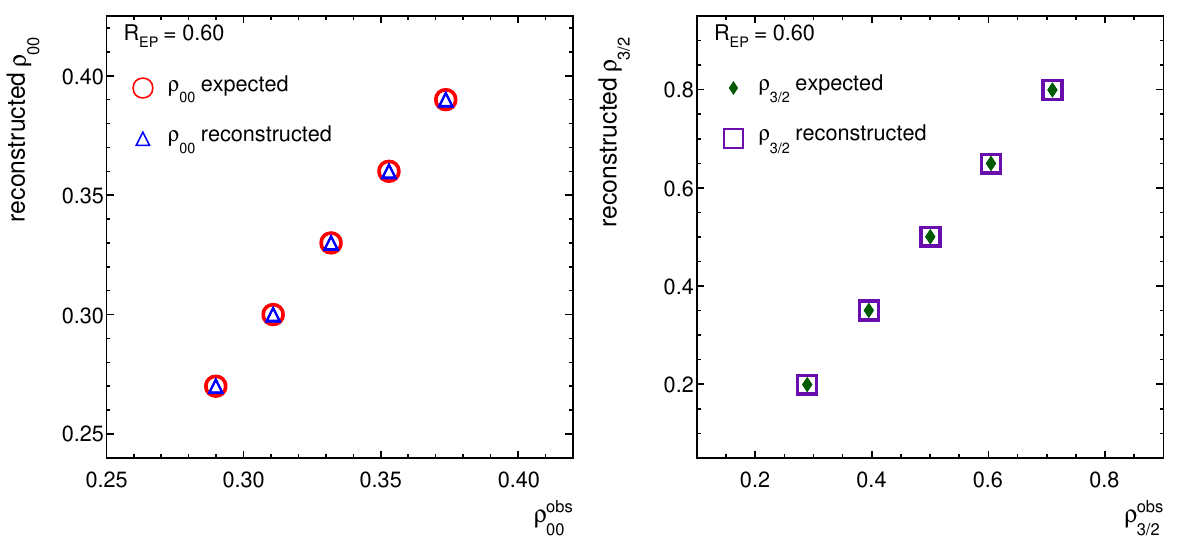}\\[4pt]
\includegraphics[width=0.99\linewidth]{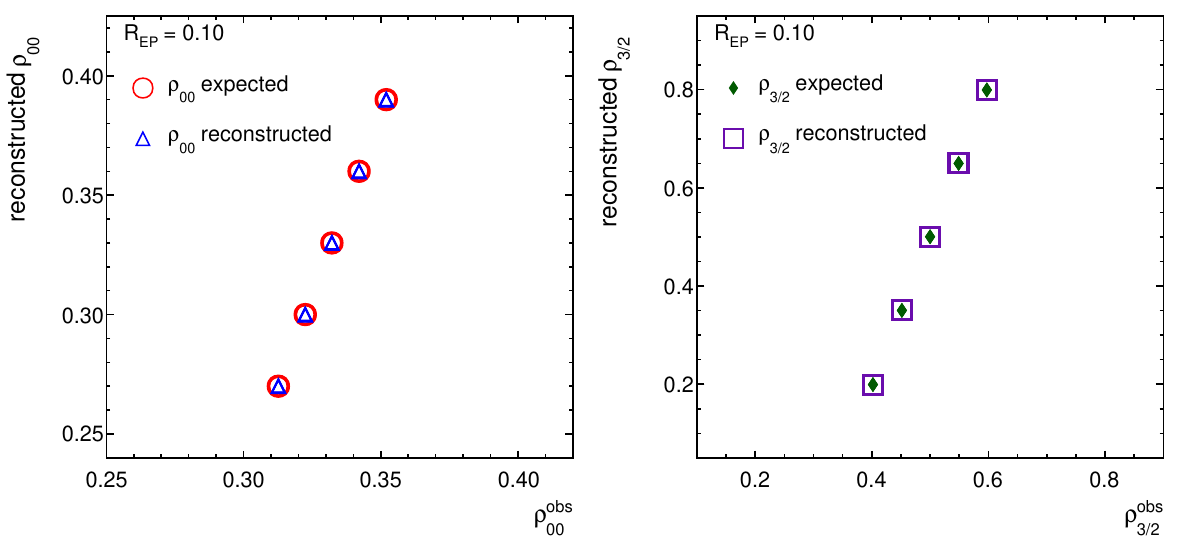}
\caption{Comparison of scalar event-plane resolution corrections for spin-1 vector mesons ($\rho_{00}$, left) and spin-$3/2$ baryons ($\rhoh$, right) at $R_{\rm EP}=0.60$ (top) and $R_{\rm EP}=0.10$ (bottom). The spin-1 markers were digitized from Fig.~2 of Tang et al.~\cite{TTZ:2018}. The spin-$3/2$ markers come from the present simulation. Circles and diamonds denote true-axis fits. Triangles and squares denote scalar-corrected values.}
\label{fig:spin1_spin32_comparison}
\end{figure}

Figure~\ref{fig:spin1_spin32_comparison} compares the two cases at $R_{\rm EP}=0.60$ and $0.10$. The spin-1 points are digitized from Fig.~2 of Tang et al.~\cite{TTZ:2018}, and the spin-$3/2$ points are those of Fig.~\ref{fig:resolution_closure}. The plots show the true-axis fits and the scalar-corrected values versus the observed alignment. For the spin-1 slope estimate, we fit the digitized observed values against the nominal input settings with the line constrained to pass through $\rho_{00}=\rho_{00}^{\rm obs}=1/3$. This gives $k=0.70$ at $R_{\rm EP}=0.60$ and $0.33$ at $R_{\rm EP}=0.10$. For spin $3/2$, the four nonzero injected deviations give pointwise ratios $(\rhoh^{\rm obs}-1/2)/(\rhoh^{\rm inj}-1/2)$ in the ranges $0.6960$--$0.7025$ and $0.3225$--$0.3267$, respectively. The corresponding analytical values are $0.700$ and $0.325$.

The spin-1 input values range from $0.27$ to $0.39$, with a largest deviation of about $0.063$ from $1/3$. Our spin-$3/2$ inputs reach $|\rhoh-1/2|=0.30$, about five times as large. The same dilution law holds over both ranges. At fixed $R_{\rm EP}$, the scalar correction amplifies the statistical uncertainty of either observed alignment by $4/(1+3R_{\rm EP})$.

\FloatBarrier
\section{A minimal model for $\Lam$ alignment}\label{sec:lam}
Motivated by studies of spin--vorticity coupling~\cite{BecattiniPiccinini:2008,Becattini:2013,Becattini:2017}, shear-induced tensor polarization~\cite{Wagner:2023,Dong:2024}, and quark-spin correlations~\cite{Kumar:2023glasma,Kumar:2023alignment,Zhang:2024}, we construct a minimal phenomenological model for $\Lam$ spin alignment incorporating thermal vorticity, hydrodynamic shear and chromodynamic field fluctuations. The beam-axis alignment is insensitive to event-plane smearing within the rotation model of Sec.~\ref{sec:ep}. The shear response coefficient and the covariance of the effective stochastic spin coupling are phenomenological inputs.

\subsection{Local spin state and rotational response}
The thermal approach relates spin polarization to the thermal vorticity of the medium~\cite{Becattini:2013,Becattini:2017,BecattiniPiccinini:2008}. Introducing the inverse-temperature four-vector $\beta^\mu(x)=u^\mu(x)/T(x)$, where $u^\mu$ is the fluid four-velocity and $T$ is the local temperature, the thermal-vorticity tensor is defined as
\begin{equation}
\varpi_{\mu\nu}=-\tfrac12(\partial_\mu\beta_\nu-\partial_\nu\beta_\mu),\qquad
g^{\mu\nu}=\operatorname{diag}(1,-1,-1,-1).
\label{eq:thermal_vorticity}
\end{equation}
Thermal vorticity is dimensionless and contains both velocity and temperature gradients. In the nonrelativistic limit at approximately uniform temperature, its spatial dual reduces to $\tfrac12\epsilon_{ijk}\varpi^{jk}\simeq\omega_i/T$, where $\bm{\omega}=\tfrac12\bm{\nabla}\times\bm{u}$ is the local angular velocity of the fluid.

In global rotating equilibrium, the density operator contains the factor $\exp[-(H-\bm\Omega\cdot\bm J_{\rm total})/T]$~\cite{Becattini:2017,BecattiniPiccinini:2008,Vilenkin:1980,BecattiniTinti:2010}. Separating the spin-dependent contribution motivates the rotational spin density matrix $\rho_\omega=e^{b_iJ_i}/\Tr(e^{b_iJ_i})$, where $b_i$ is the dimensionless rotational coupling. Relativistic equilibrium spin density matrices for particles of arbitrary spin have been obtained in Ref.~\cite{PalermoBecattini:2023}. To include an independent tensor response, we introduce a coupling $c_{ij}$ to the quadrupole operator $\Sig_{ij}$ and write the local spin state in normalized exponential form~\cite{Jaynes:1957},
\begin{equation}
\rho_{\rm cell}(x,p)=\frac{e^{b_iJ_i+c_{ij}\Sig_{ij}}}{Z(x,p)},\qquad
Z=\Tr e^{b_iJ_i+c_{ij}\Sig_{ij}},\qquad c_{ij}=c_{ji},\quad c_{ii}=0.
\label{eq:cell_gibbs}
\end{equation}
Here $J_i=\Sig_i$ in the notation of Sec.~\ref{sec:rho}, and $b_i$ and $c_{ij}$ are real, dimensionless couplings defined in the baryon rest frame. The normalized exponential is positive definite and has unit trace. We introduce the quadrupole coupling phenomenologically and discuss its connection with hydrodynamic shear in the following subsection.

For the purely rotational state ($c_{ij}=0$), we define $x_b=|\bm b|$ and choose the quantization axis along $\hat{\bm b}_{\omega}=\bm b/x_b$. The spin-substate populations are $\rho_{mm}^{(\omega)}=e^{mx_b}/Z_\omega$, with $m=\pm3/2,\pm1/2$. Summing over the four substates for $Z_\omega$ and the two $|m|=3/2$ substates for the alignment in Eq.~\eqref{eq:combined_population}, we obtain
\begin{align}
Z_\omega&=2\cosh(3x_b/2)+2\cosh(x_b/2),\nonumber\\
\rhoh(\hat{\bm b}_{\omega})&=\frac{2\cosh(3x_b/2)}{Z_\omega}
=1-\frac{1}{2\cosh x_b}.
\label{eq:rotating_population}
\end{align}
The alignment is enhanced along the rotational coupling direction and approaches $1/2$ as the coupling vanishes.

The rotational state is axially symmetric about $\hat{\bm b}_{\omega}$. Together with tracelessness, this fixes the tensor form $T^{(\omega)}_{ij}=A(x_b)(\hat b_{\omega i}\hat b_{\omega j}-\delta_{ij}/3)$. Equation~\eqref{eq:rho32} gives its longitudinal projection as $2A(x_b)/3=2\rhoh(\hat{\bm b}_{\omega})-1$. Substituting Eq.~\eqref{eq:rotating_population} and projecting along an arbitrary quantization axis $\nh$, we obtain
\begin{align}
T^{(\omega)}_{ij}&=\tfrac32(1-\operatorname{sech}x_b)
\left(\hat b_{\omega i}\hat b_{\omega j}-\tfrac13\delta_{ij}\right),\nonumber\\
\rhoh(\nh)-\tfrac12&=\tfrac12(1-\operatorname{sech}x_b)
P_2(\nh\cdot\hat{\bm b}_{\omega}).
\label{eq:rotating_tensor}
\end{align}
These expressions are exact within the rotational Gibbs ansatz. For nonzero coupling, rotation enhances the alignment along $\hat{\bm b}_{\omega}$ and suppresses it along perpendicular directions.

Using $P_i=\hat b_{\omega i}\partial_{x_b}\ln Z_\omega$ and expanding Eq.~\eqref{eq:rotating_tensor} in the weak-coupling limit $x_b\ll1$, we obtain
\begin{equation}
P_i=\tfrac54 b_i+O(b^3),\qquad
T^{(\omega)}_{ij}=\tfrac34\left(b_ib_j-\tfrac13\delta_{ij}b^2\right)+O(b^4).
\label{eq:vorticity_quadrupole}
\end{equation}
Thus, vector polarization is linear in the rotational coupling, whereas quadrupole polarization begins at quadratic order.

\subsection{Shear coupling}
Hydrodynamic gradients can induce vector polarization in spin-$1/2$ fermions~\cite{BBP:2021,LiuYin:2021}, and shear can induce tensor polarization in spin-1 particles~\cite{Wagner:2023,Dong:2024}. For free massive vector bosons at local equilibrium, spin alignment begins at second order in thermodynamic gradients~\cite{ZhangHuangBecattiniSheng:2025}. We introduce an effective linear shear response for $\Lam$ through the tensor coupling $c_{ij}$ in Eq.~\eqref{eq:cell_gibbs}.

Introducing the transverse projector $\Delta^{\mu\nu}=g^{\mu\nu}-u^\mu u^\nu$ and the expansion scalar $\theta=\partial_\lambda u^\lambda$, we define the hydrodynamic shear tensor~\cite{RomatschkeRomatschke:2007,GaleJeonSchenke:2013}
\begin{equation}
\sigma^{\mu\nu}=\tfrac12\left(\Delta^{\mu\lambda}\partial_\lambda u^\nu+
\Delta^{\nu\lambda}\partial_\lambda u^\mu\right)-\tfrac13\Delta^{\mu\nu}\theta.
\label{eq:hydrodynamic_shear}
\end{equation}
The tensor $\sigma^{\mu\nu}$ is symmetric, traceless and transverse to $u^\mu$. With our metric, its spatial components in the fluid rest frame equal minus the symmetric traceless velocity gradient formed with Euclidean spatial derivatives. We use $\sigma^{\mu\nu}$ in this convention as the source of the effective shear-induced spin alignment.

Motivated by the shear-induced tensor responses of spin-1 particles~\cite{Dong:2024,Wagner:2023}, we relate $c_{ij}$ to the hydrodynamic shear through a dimensionless phenomenological coefficient $\chi$, whose magnitude and sign remain undetermined.

For the pure tensor coupling ($b_i=0$), we define $C=c_{ij}\Sig_{ij}$. The Clifford algebra of the spin-$3/2$ quadrupole operators~\cite{WHZ:2003}, together with the normalization in Eq.~\eqref{eq:operator_norms}, gives $C^2=\ell^2I_4$, where $\ell^2=3c_{ij}c_{ij}/2$. Consequently,
\[
e^C=\cosh\ell\,I_4+\frac{\sinh\ell}{\ell}C.
\]
Using $\Tr C=0$ and the trace identity in Eq.~\eqref{eq:operator_norms}, we obtain
\begin{equation}
Z_c=4\cosh\ell,\qquad
T^{(c)}_{ij}=\tfrac32\frac{\tanh\ell}{\ell}c_{ij}
=\tfrac32c_{ij}+O(c^3),
\label{eq:exact_tensor_response}
\end{equation}
with the continuous limit at $\ell=0$. The leading tensor response is linear in $c_{ij}$.

For $|\bm b|\ll1$ and $\ell\ll1$, expanding Eq.~\eqref{eq:cell_gibbs} and using Eqs.~\eqref{eq:vorticity_quadrupole} and~\eqref{eq:exact_tensor_response}, we obtain
\begin{equation}
T^{\rm cell}_{ij}=\tfrac32c_{ij}
+\tfrac34\left(b_ib_j-\tfrac13\delta_{ij}b^2\right)
+O(c^3,b^2c,b^4).
\label{eq:cell_response}
\end{equation}
At fixed $c_{ij}$, time reversal makes the quadrupole response even in $\bm b$, so the mixed term linear in both couplings vanishes. The pure-tensor result in Eq.~\eqref{eq:exact_tensor_response} excludes a term quadratic in $c_{ij}$.

\medskip
\noindent\textit{Chromodynamic field fluctuations.}
Motivated by quark-spin correlations generated by glasma fields~\cite{Kumar:2023glasma}, we introduce a dimensionless stochastic spin coupling in the baryon rest frame through $b_i\to b_i+\xi_i$, with $\expv{\xi_i}_F=0$ at fixed $(x,p)$ and hydrodynamic sources. Averaging Eq.~\eqref{eq:cell_response} over these fluctuations gives the additional quadrupole contribution
\begin{equation}
T_{ij}^{(F)}=\tfrac34\left(C_{ij}^{F}-\tfrac13\delta_{ij}C_{kk}^{F}\right),\qquad
C_{ij}^{F}=\expv{\xi_i\xi_j}_F.
\label{eq:field_quadrupole}
\end{equation}
The covariance is a phenomenological input. The expansion assumes fluctuations weak enough to neglect higher moments. Isotropic fluctuations give no contribution at this order.

\subsection{Minimal model for beam-axis alignment}\label{sec:emission_averaging}
We combine the rotational, shear and chromodynamic field contributions in Eqs.~\eqref{eq:cell_response} and~\eqref{eq:field_quadrupole}. In the baryon rest frame, the rotational and tensor couplings are
\begin{equation}
b_i=\tfrac12\epsilon_{ijk}\varpi'^{jk},\qquad
c_{ij}=\frac{\chi}{T}\sigma'_{\langle ij\rangle},
\label{eq:local_response_couplings}
\end{equation}
Here $\epsilon_{123}=1$ and the prime denotes the baryon rest frame. Angle brackets on spatial indices denote the three-dimensional symmetric traceless projection in that frame, $\sigma'_{\langle ij\rangle}=\sigma'_{ij}-\tfrac13\delta_{ij}\sigma'_{kk}$, with spatial indices contracted using the Euclidean metric.

Using Eq.~\eqref{eq:rho32} and assuming a field covariance axially symmetric about the beam, with $C_{BB}^{F}=C_\parallel$ and $C_{kk}^{F}=C_\parallel+2C_\perp$, we obtain the beam-axis alignment $\rhoh^B\equiv\rhoh(\Bh)$,
\begin{equation}
\begin{aligned}
\rhoh^B\simeq{}&\tfrac12+\tfrac38\expv{b_B^2-\tfrac13 b^2}\\
&+\tfrac{3\chi}{4}\expv{\frac{\sigma'_{\langle BB\rangle}}{T}}
+\tfrac14\expv{C_\parallel-C_\perp}.
\end{aligned}
\label{eq:final_phenomenological_model}
\end{equation}
Here $C_\parallel$ and $C_\perp$ are the longitudinal and transverse variances, and $\sigma'_{\langle BB\rangle}=\hat B_i\hat B_j\sigma'_{\langle ij\rangle}$ is the beam-axis projection of the traceless shear. Angle brackets around a quantity denote an average over the baryon ensemble for the chosen kinematic and event selections. The three shifts in Eq.~\eqref{eq:final_phenomenological_model} are
\begin{equation}
\begin{aligned}
\rhoh^B\simeq\tfrac12
&+\underbrace{\delta\rho_{\omega}}_{\text{thermal vorticity}}
+\underbrace{\delta\rho_{\rm shear}}_{\text{hydrodynamic shear}}\\
&+\underbrace{\delta\rho_{\rm field}}_{\text{anisotropic covariance}}\,.
\end{aligned}
\label{eq:alignment_decomposition}
\end{equation}
In the weak-coupling regime, $\delta\rho_{\omega}$ is quadratic in thermal vorticity, $\delta\rho_{\rm shear}$ is linear in hydrodynamic shear, and $\delta\rho_{\rm field}$ is proportional to the anisotropy of the effective spin-coupling covariance. Their relative magnitudes and kinematic dependence remain model inputs.

\section{Summary and outlook}\label{sec:sum}

We investigated the spin polarization and tensor alignment of spin-$3/2$ baryons in relativistic heavy-ion collisions. Using the Cartesian multipole decomposition of the spin density matrix and the helicity formalism, we establish the connection between experimentally accessible decay observables and the vector, quadrupole, and octupole polarization moments. For parity-conserving decays such as $\Lam\to pK^-$, the full angular distribution, with the daughter spin unobserved, probes all five independent quadrupole components. The integration over the azimuthal angle isolates the longitudinal quadrupole component and allows the extraction of $\rhoh$. With the daughter spin unobserved, sensitivity to vector and octupole polarization requires a nonzero helicity asymmetry. 

We model finite event-plane resolution as a rotation of the reference axes about the beam. For symmetric, factorized plane errors, the conventional scalar correction recovers the true alignment when the two diagonal quadrupole components transverse to the quantization axis are equal. The factor is identical for spin-1 and spin-$3/2$ alignment because both observables are projections of a rank-two tensor.

A toy Monte Carlo simulation of the decay $\Lam\to pK^-$ reproduces the expected polar angular distributions and validates the extraction of the input spin alignment within the statistical precision of the simulated samples. For axially symmetric spin configurations, the conventional scalar correction successfully recovers the alignment along the true quantization axis within statistical uncertainties. The statistical uncertainty associated with the corrected alignment increases as the event-plane resolution decreases. The comparison with published spin-1 simulations illustrates the common geometrical response.

We constructed a phenomenological model for $\Lam$ beam-axis alignment. In the weak-coupling expansion, the rotational contribution is quadratic in thermal vorticity and the shear contribution is linear in the hydrodynamic shear tensor. The leading field contribution is governed by the traceless part of the effective spin-coupling covariance. The relative magnitudes and kinematic dependence of these contributions depend on the model inputs.
Future measurements of $\Lam$ alignment along different reference axes, as a function of transverse momentum and multiplicity, could help constrain the shear response and the transfer of field-induced spin correlations to the baryon.

\section*{Acknowledgments}

The authors thank Prof. Amaresh Jaiswal and Dr. Manu Kurian 
for fruitful discussions and valuable suggestions. D.B. wishes 
to thank the Council of Scientific and Industrial Research 
(CSIR), Government of India, for financial support. A.S. 
acknowledges the Indian Institute of Technology Bombay for 
the Institute Postdoctoral Fellowship.
\appendix
\section{Spin-3/2 matrices and normalization identities}\label{app:spin32_matrices}

\subsection{Matrix representation and physical states}
In the ordered basis $m=3/2,1/2,-1/2,-3/2$, a general Hermitian density matrix has the form
\begin{equation}
\rho=\begin{pmatrix}
p_1&a&b&c\\
a^*&p_2&d&e\\
b^*&d^*&p_3&f\\
c^*&e^*&f^*&p_4
\end{pmatrix},\qquad
\sum_{r=1}^4p_r=1,
\label{eq:general_matrix_appendix}
\end{equation}
where the real diagonal entries $p_r$ are the spin populations and $a,b,c,d,e,f$ are the complex spin coherences. The four diagonal entries and twelve real coherence parameters give sixteen real quantities before normalization. A physical state additionally requires nonnegative eigenvalues. In particular, $p_r\ge0$ and $|\rho_{rs}|^2\le p_rp_s$ are necessary conditions; these one- and two-dimensional principal-minor conditions alone do not guarantee positivity of a general $4\times4$ matrix.

Let $\lambda_r$ be the four eigenvalues of $\rho$. For a physical state, $\lambda_r\geq0$ and $\sum_r\lambda_r=1$. The trace is invariant under a unitary change of basis, so $\Tr(\rho^2)=\sum_r\lambda_r^2$. Cauchy--Schwarz gives
\[
1=\biggl(\sum_r\lambda_r\biggr)^2\leq4\sum_r\lambda_r^2,
\]
with equality only when all four eigenvalues are $1/4$. For the upper bound, $0\leq\lambda_r\leq1$ gives $\lambda_r^2\leq\lambda_r$, hence $\sum_r\lambda_r^2\leq1$. Equality requires one eigenvalue equal to one and the others zero, so $\rho$ is a rank-one projector.

The spin-raising and spin-lowering operators are $J_\pm=J_x\pm\ii J_y$. Their action and that of $J_z$ on the spin eigenstates are
\begin{equation}
J_z|j,m\rangle=m|j,m\rangle,\qquad
J_\pm|j,m\rangle=\sqrt{j(j+1)-m(m\pm1)}\,|j,m\pm1\rangle,
\label{eq:spin_generators}
\end{equation}
with $j=3/2$. Explicitly,
\begin{equation}
J_z=\tfrac12\begin{pmatrix}3&0&0&0\\0&1&0&0\\0&0&-1&0\\0&0&0&-3\end{pmatrix},\qquad
J_+=\begin{pmatrix}0&\sqrt3&0&0\\0&0&2&0\\0&0&0&\sqrt3\\0&0&0&0\end{pmatrix},\qquad J_-=J_+^\dagger.
\label{eq:explicit_spin_matrices}
\end{equation}
The remaining matrices are $J_x=(J_++J_-)/2$ and $J_y=(J_+-J_-)/(2\ii)$. They are Hermitian and satisfy Eq.~\eqref{eq:spin_algebra}.

\subsection{Traceless operators and their normalization}
The quadratic subtraction in Eq.~\eqref{eq:quadrupole_operator} follows immediately from $\sum_iJ_i^2=15I_4/4$. Let $C_{ijk}=\tfrac16\sum_{\rm perm}J_iJ_jJ_k$ denote the completely symmetrized cubic spin operator. The double-commutator identity $\sum_i[J_i,[J_i,J_k]]=2J_k$ and the quadratic Casimir relation give
\begin{equation}
\sum_iJ_iJ_kJ_i=\bigl[j(j+1)-1\bigr]J_k=\tfrac{11}{4}J_k,
\qquad \sum_iC_{iik}=\tfrac{41}{12}J_k.
\end{equation}
The contraction of $\delta_{ij}J_k+\delta_{jk}J_i+\delta_{ki}J_j$ is $5J_k$, fixing the coefficient $41/60$ in Eq.~\eqref{eq:octupole_operator}. The longitudinal quadrupole and octupole spin operators are
\begin{align}
\Sig_{zz}&=J_z^2-\tfrac54I_4=\operatorname{diag}(1,-1,-1,1),\nonumber\\
\Sig_{zzz}&=J_z^3-\tfrac{41}{20}J_z
=\operatorname{diag}(3/10,-9/10,9/10,-3/10).
\label{eq:longitudinal_operators_appendix}
\end{align}

Operators of different irreducible ranks are orthogonal under the matrix-trace inner product. Within each rank, rotational invariance fixes the tensor form of the trace contractions
\begin{align}
\Tr(\Sig_i\Sig_j)&=5\delta_{ij},\nonumber\\
\Tr(\Sig_{ij}\Sig_{kl})&=6\mathcal P^{(2)}_{ij,kl},\qquad
\Tr(\Sig_{ijk}\Sig_{lmn})=\tfrac92\mathcal P^{(3)}_{ijk,lmn}.
\label{eq:operator_norms}
\end{align}
Here $\mathcal P^{(r)}$ projects onto symmetric traceless rank-$r$ Cartesian tensors. For rank two,
\begin{equation}
\mathcal P^{(2)}_{ij,kl}=\tfrac12(\delta_{ik}\delta_{jl}+\delta_{il}\delta_{jk})-\tfrac13\delta_{ij}\delta_{kl}.
\end{equation}
For a symmetric rank-three tensor $B_{ijk}$, the rank-three projector is specified by its action,
\begin{equation}
(\mathcal P^{(3)}B)_{ijk}=B_{ijk}-\tfrac15\bigl(\delta_{ij}B_{llk}+\delta_{jk}B_{lli}+\delta_{ki}B_{llj}\bigr).
\end{equation}
It acts as the identity on $R_{ijk}$ because the latter is symmetric and traceless.

The coefficients in Eq.~\eqref{eq:operator_norms} follow from $\Tr(\Sig_z^2)=5$, $\Tr(\Sig_{zz}^2)=4$, and $\Tr(\Sig_{zzz}^2)=9/5$, with $\mathcal P^{(2)}_{zz,zz}=2/3$ and $\mathcal P^{(3)}_{zzz,zzz}=2/5$. These normalizations determine Eq.~\eqref{eq:rho}. For example, its vector term gives $\Tr(\rho\Sig_k)=\tfrac14\tfrac45(5P_k)=P_k$. The rank-two and rank-three contractions similarly give $\tfrac14\tfrac23(6T_{kl})=T_{kl}$ and $\tfrac14\tfrac89(\tfrac92R_{lmn})=R_{lmn}$. Orthogonality also yields
\begin{equation}
\Tr\rho^2=\tfrac14+\tfrac15P_iP_i+\tfrac16T_{ij}T_{ij}+\tfrac29R_{ijk}R_{ijk}.
\label{eq:rho_purity}
\end{equation}
For a physical state, $1/4\le\Tr\rho^2\le1$, so the sum of the three non-scalar terms cannot exceed $3/4$. This necessary purity bound does not replace the eigenvalue condition in Eq.~\eqref{eq:rho_physical}.

\section{Decay formalism}\label{app:decay}

\subsection{Helicity rotation and the polar distribution}\label{app:helicity_rotation}
In the convention of Eq.~\eqref{eq:helicity_amplitude}, the spin rotation is $U(\phi^*,\theta^*,0)=e^{-\ii\phi^*J_z}e^{-\ii\theta^*J_y}$, with $D^J_{Mh}=\langle J,M|U|J,h\rangle$. For fixed daughter helicity $h$, the Wigner-matrix orthogonality relation gives~\cite{JacobWick:1959,Chung:1971}
\[
\int\dd\Omega^*\,D^{J*}_{Mh}(\phi^*,\theta^*,0)D^J_{M'h}(\phi^*,\theta^*,0)
=\frac{4\pi}{2J+1}\delta_{MM'}.
\]
For $J=3/2$ the factor on the right is $\pi$, which cancels the prefactor in Eq.~\eqref{eq:helicity_density}. The angular integral then reduces to $\sum_M\rho_{MM}\sum_h w_h=1$ by unit trace and helicity-weight normalization.

For equal daughter-helicity weights, integration over the full azimuth $\phi^*$ eliminates the off-diagonal terms of the parent density matrix. For each parent spin projection $M$, the sum $F_M(\cos\theta^*)=\sum_{h=\pm1/2}|d^{3/2}_{Mh}(\theta^*)|^2$ gives the polar angular function. Evaluating the reduced Wigner matrix elements yields
\begin{equation}
\begin{aligned}
F_{\pm3/2}(\cos\theta^*)&=\tfrac34(1-\cos^2\theta^*),\\
F_{\pm1/2}(\cos\theta^*)&=\tfrac14(1+3\cos^2\theta^*).
\end{aligned}
\label{eq:helicity_polar_shapes}
\end{equation}
Both functions integrate to unity over $-1\leq\cos\theta^*\leq1$. Grouping the diagonal parent populations by $|M|$ gives
\[
\frac1N\frac{\dd N}{\dd\cos\theta^*}
=\rhoh F_{3/2}(\cos\theta^*)+(1-\rhoh)F_{1/2}(\cos\theta^*),
\]
which recovers Eq.~\eqref{eq:Wstrong} with $\rhoh=\rhoh(\hat{\bm z})$.

\subsection{Helicity projectors and odd multipoles}\label{app:odd_multipoles}
On a $J_n$ eigenstate of eigenvalue $m_n$, the polynomial $J_n(9/4-J_n^2)$ has eigenvalues $+1$ for $m_n=+1/2$, $-1$ for $m_n=-1/2$, and zero for $m_n=\pm3/2$. It therefore equals $\Delta\Pi_n$ in Eq.~\eqref{eq:helicity_projector_difference}. Contracting Eq.~\eqref{eq:octupole_operator} with $n_in_jn_k$ gives $n_in_jn_k\Sig_{ijk}=J_n^3-41J_n/20$. Thus $\Delta\Pi_n=J_n/5-n_in_jn_k\Sig_{ijk}$, which yields the vector and octupole terms upon taking its expectation value.

The individual projectors are $\Pi_{\pm1/2}=\tfrac12(\Pi_{\lvert m\rvert=1/2}\pm\Delta\Pi_n)$. Together with $w_{\pm1/2}=(1\pm\alpha)/2$, this gives $W_\pm=(1\pm\alpha)(E\pm O)/(8\pi)$, where $E$ and $O$ are defined in Sec.~\ref{sec:parity_violating}. Their sum and normalized difference give Eqs.~\eqref{eq:Wtensor} and~\eqref{eq:daughter_longitudinal_polarization}, respectively.

For the polar projection, let the overbar denote an average over the full azimuth at fixed $u=\cos\theta^*$. The vector average is $\overline{P_in_i}=P_zu$, and Eq.~\eqref{eq:five_angular_structures} gives $\overline{T_{ij}n_in_j}=T_{zz}P_2(u)$. For the octupole, symmetry gives $\overline{R_{ijk}n_in_jn_k}=R_{zzz}u^3+\tfrac32(R_{xxz}+R_{yyz})u(1-u^2)$. Tracelessness implies $R_{xxz}+R_{yyz}=-R_{zzz}$, so the octupole average is $R_{zzz}P_3(u)$, with $P_3(u)=(5u^3-3u)/2$. These averages yield Eq.~\eqref{eq:Wpol}.

\section{Event generation and fit quality}\label{app:mc}
We first sample the parent projection $M$ from $\rho^{\rm inj}$. At fixed $M$, we draw $u=\cos\theta^*$ by rejection from $\sum_{h=\pm1/2}|d^{3/2}_{Mh}(\theta^*)|^2$, the normalized polar density for equal helicity weights, and draw $\phi^*$ uniformly.

We estimate the fit uncertainty from the Fisher information. For bin $i$, the expected count $E_i$ is the exact bin integral of the fitted distribution multiplied by the total count $N_{\rm MC}$. We assess fit quality using Pearson's $\chi^2=\sum_i(n_i-E_i)^2/E_i$ and bin pulls $(n_i-E_i)/\sqrt{E_i}$, where $n_i$ is the observed count. The fixed total and the fitted alignment each remove one degree of freedom, leaving $50-1-1=48$.

The closure residual $\rhoh^{\rm corr}-\rhoh^{\rm rec}$ pairs two estimates from the same decays. Its variance is the sum of the individual variances minus twice their covariance.
\bibliographystyle{apsrev4-2}
\bibliography{ref}

\end{document}